\documentclass[12pt,reqno]{amsart}

\usepackage{amssymb,mathtools,bm,bbm}
\usepackage{tikz}
\usepackage{cite}
\usepackage{etoolbox}
\usepackage[truedimen,top=3truecm,bottom=3truecm,left=2.5truecm,right=2.5truecm]{geometry}
\usepackage{bookmark}

\patchcmd{\subsection}{-.5em}{.3\baselineskip}{}{}

\newtheorem{theorem}{Theorem}[section]
\newtheorem{lemma}[theorem]{Lemma}
\newtheorem{proposition}[theorem]{Proposition}
\newtheorem{cor}[theorem]{Corollary}

\theoremstyle{definition}
\newtheorem{remark}[theorem]{Remark}

\numberwithin{equation}{section}

\newcommand{\C}{\mathbb{C}}
\newcommand{\R}{\mathbb{R}}
\newcommand{\Z}{\mathbb{Z}}
\renewcommand{\epsilon}{\varepsilon}
\renewcommand{\phi}{\varphi}

\newcommand{\til}{\widetilde}
\newcommand{\what}{\widehat}
\newcommand{\bp}{{\bm p}}
\newcommand{\bk}{{\bm k}}
\newcommand{\bx}{{\bm x}}
\newcommand{\by}{{\bm y}}

\newcommand{\<}{\langle}
\renewcommand{\>}{\rangle}
\DeclareMathOperator{\tr}{Tr}

\begin{document}

	\title[Stability and Thermodynamic Limit of $N+M$ Systems]{Stability and Thermodynamic Limit of $N+M$ Fermion Systems with Point Interactions}
	\author[Y. Goto]{Yukimi Goto}
	\address{Graduate School of Mathematical Sciences, University of Tokyo, Komaba, Meguro-ku, Tokyo 153-8914,
		Japan}
	\email{yukimi@ms.u-tokyo.ac.jp}

	\begin{abstract}
		We study a system of $N$ fermions of one species and $M$ fermions of another species, with equal mass, interacting via a zero-range potential between the two species.
		For the quadratic form associated with the so-called Skornyakov--Ter-Martirosyan extension, we show the following.
		First, we prove stability in two and three dimensions in the sense that the ground state energy is bounded below by $-C(N+M)$.
		Second, we establish the existence of the thermodynamic limit in three dimensions.
		For positive scattering length and equal densities, we also give the leading asymptotics of the ground state energy density in the low-density limit.
		Moreover, for $N=M$ and positive scattering length, the ground state energy in the whole space is exactly $N$ times the two-body bound state energy.
		Our analysis of stability is based on applying Lieb's spin-reflection positivity for Hubbard models and then passing to the continuum limit.
	\end{abstract}
	\maketitle
	\section{Introduction}
	Ultracold atomic Fermi gases are attracting considerable interest in modern condensed matter physics because the scattering length can be tuned experimentally using Feshbach resonances~\cite{RegalJin2003,Chin2010}.
	Such gases are described by systems with zero-range interactions.
	In nuclear physics, the two-body problem with zero-range interactions was studied by Bethe and Peierls~\cite{BP1935a,BP1935b} and the three-body problem by Skornyakov and Ter-Martirosyan~\cite{STM}.
	In two or more dimensions, however, the $\delta$ interaction is too singular to obtain a reasonable quadratic form on the form domain of the free Hamiltonian.
	Nevertheless, in two and three dimensions, the two-particle system is mathematically well understood in terms of self-adjoint extensions of the free Hamiltonian with appropriate boundary conditions~\cite{AGHH}.
	For many-particle systems, a fundamental question is whether one can construct a self-adjoint Hamiltonian with point interactions that is bounded below (stability of the first kind).
	Moreover, particle statistics play a crucial role since it is known that three-particle systems with point interactions are unstable for bosons, which is referred to as the Thomas effect~\cite{Thomas,MF,MF1962}.
	For fermions, the existence of a self-adjoint Hamiltonian bounded below has been established under suitable conditions~\cite{CDFM,CFT2015,DFT1994,Minlos2011,Minlos2011Remark,Minlos2012,Minlos2014,Minlos2014II,MS2017,MS2018}.

	In three dimensions, the stability of the $2+1$ fermionic system (two fermions of one species plus another one) has been widely studied~\cite{DFT1994,Minlos2012,Minlos2014,Minlos2014II}.
	For the $N+1$ fermion system, sufficient conditions for stability were obtained in~\cite{CDFM,CFT2015}.
	Subsequently, Moser and Seiringer~\cite{MS2017} established stability under a condition on the mass ratio independent of $N$.
	They also proved stability for the $2+2$ fermion system~\cite{MS2018} under suitable conditions (see also~\cite{MP2016} for earlier numerical results).
	On the other hand, the stability of the general $N+M$ system was raised as an open problem in~\cite{MS2017}.
	In two dimensions, the construction of Hamiltonians with point interactions and the stability of the Fermi polaron were investigated in~\cite{DFT1994,GH2022,GL2018,GL2019}.

	The purpose of our study is to prove stability of equal-mass $N+M$ fermion systems in two and three dimensions.
	More precisely, we prove that the ground state energy is bounded below by $-C(N+M)$, where $C$ is independent of $N$ and $M$.
	Such a bound is known as stability of the second kind and is essential to the stability of matter~\cite{LiSe}.
	In three dimensions, we also prove the existence of the thermodynamic limit.
	Moreover, for positive scattering length, the ground state energy of the $N+N$ system in the whole space is exactly $N$ times the two-body bound state energy.
	An important point is that our approach to proving stability is completely different from that of~\cite{MS2017,MS2018}.
	In fact, Moser and Seiringer analyse the charge form in continuous space.
	In contrast, we first establish stability of a lattice Hamiltonian by using Lieb's spin-reflection positivity argument~\cite{Lieb1989} for Hubbard models.
	This allows us to prove the desired stability by taking the continuum limit of the corresponding charge form.
	This procedure avoids the technical annoyances coming from renormalization in continuous space, since the lattice realization provides a natural regularization.
	This strategy of the proof is one of the novel features in the present paper.
	For earlier work on lattice models of two-component Fermi gases in two and three dimensions, see~\cite[Sect.~III~B]{WC2012}.

	Now we proceed to formulate our model and results precisely.
	For $N,M\ge1$, we consider a system of $N$ fermions of one species and $M$ fermions of another species with equal masses.
	In other words, we think of the two species as spin-up ($\uparrow$) and spin-down ($\downarrow$) fermions, respectively.
	The formal Hamiltonian of the point-interacting system is
	\begin{equation}
		H=H_0 -\gamma \sum_{i=1}^N\sum_{j=1}^M \delta(x_i-y_j), \quad H_0:=-\sum_{i=1}^N \Delta_{x_i} -\sum_{j=1}^M \Delta_{y_j},
		\end{equation}
		where $\gamma>0$ and $\Delta_{x_i}$ and $\Delta_{y_j}$ are the free Laplacians with respect to $x_i, y_j \in \R^d\ (d=2,3)$, respectively.
		The free Hamiltonian $H_0$ acts in the space $\mathcal{H}:=L_{\rm as}^2(\R^{dN})\otimes  L_{\rm as}^2(\R^{dM})$,  where the space $L_{\rm as}^2(\R^{dm}):=\bigwedge^m L^2(\R^d)$ consists of antisymmetric functions of $m$ variables.
		We also use the notation $H_{\rm as}^s(\R^{dm})=L^2_{\rm as}(\R^{dm})\cap H^s(\R^{dm})$ and $\hat{\bx}_A=(x_i)_{i \notin A} $ for a label set $A\subset \{1,2,\dots, N\}$.
		The precise meaning of the formal expression of $H$ is given in the sense of the quadratic form~\cite{FDTA, GH2022} associated with the STM extension.

		For $\lambda>0$, we define $G_\lambda:=(H_0+\lambda)^{-1}$.
		In momentum space $G_\lambda$ acts by multiplication; for ${\bm p}_N=(p_1,\dots,p_N)$ and ${\bm k}_M=(k_1,\dots,k_M)$
		\[
		G_\lambda({\bm p}_N, {\bm k}_M):=\left(|{\bm p}_N|^2 +|{\bm k}_M|^2+\lambda\right)^{-1}.
		\]
		For a surface charge $\xi =(\xi_{ij})$, with $\xi_{ij} \in L^{2}(\R^{d(N+M-1)})$, we also write $G_\lambda \xi$ for the potential generated by $\sum_{ij}\xi_{ij}\delta(x_i-y_j)$: with $\sum_{(i,j)}:=\sum_{i=1}^N\sum_{j=1}^M$
		\[
		\widehat{G_\lambda \xi}({\bm p}_N, {\bm k}_M):=\sum_{(i,j)}\widehat{G_\lambda \xi_{ij}}({\bm p}_N, {\bm k}_M)
		=(2\pi)^{-d/2}G_\lambda({\bm p}_N, {\bm k}_M)\sum_{(i,j)}\what{\xi_{ij}}(P_{ij},\hat{\bm p}_i, \hat{\bm k}_j)
		\]
		where $P_{ij}:=p_i+k_j$, and $\hat{\bm p}_i, \hat{\bm k}_j$ denote the vectors obtained by omitting $p_i$ and $k_j$ from ${\bm p}_N$, ${\bm k}_M$, respectively.
		We require each $\what \xi_{ij}$ to be antisymmetric under permutations of $\hat{\bp}_i$ and of $\hat{\bk}_j$, respectively.
		In two dimensions, the charge space is
		\begin{equation}
			\label{defeq.2dcharge}
			\begin{split}
			\mathcal{D}&:=\left\{\xi_{ij} \in L^2(\R^{2(N+M-1)})\colon \int_{\R^{2(N+M-1)}}  \ln(2+|{\bm P}|^2 )|\what \xi_{ij}({\bm P})|^2\,d{\bm P}<\infty \right\},
			\end{split}
			\end{equation}
			where $ {\bm P}=(P_{ij}, \what \bp_i, \what\bk_j)$; see also~\cite[Sect.~6]{GH2022}.
			Hereafter we use the notation $\mathcal{D}_2:= \mathcal{D}$; $\mathcal{D}_3:=H^{1/2}(\R^{3(N+M-1)})$.
		Then we require~\cite{FDTA}
		\[
		\what{\xi}_{ij}(q, \hat{\bp}_i, \hat{\bk}_j)=(-1)^{i+j}\what{\xi}_{11}(q, \hat{\bp}_i, \hat{\bk}_j) \quad(q\in\R^d).
		\]
		For $\alpha \in \R$, we consider the quadratic form $F_\alpha$ defined by
		\begin{equation}
			\label{eqdef.F}
			\begin{split}
				D(F_\alpha)
				&:=
				\left\{\psi \in \mathcal{H}\colon
				\psi=\phi_\lambda +G_\lambda \xi, \; \phi_\lambda \in \mathcal{H}\cap H^1(\R^{d(N+M)}),\quad \xi =(\xi_{ij})\in \bigoplus_{(i,j)} \mathcal{D}_d
				\right\}\\
				F_\alpha[\psi]&:=\|(H_0+\lambda)^{1/2}\phi_\lambda\|_2^2-\lambda \|\psi\|_2^2+T_\lambda[\xi]-\frac{\alpha}{8\pi} \underbrace{\sum_{i=1}^N\sum_{j=1}^M\|\xi_{ij}\|_2^2}_{\|\xi\|_2^2},
				\end{split}
				\end{equation}
				where $\xi$ satisfies the above symmetry conditions and
				\begin{align}
					\label{eqdef.T} T_\lambda[\xi]:=T^{\rm{diag}}_\lambda[\xi]&+T^{\rm{off}}_\lambda[\xi]\\
					T^{\rm{diag}}_\lambda[\xi]:=\frac{1}{8\pi}\sum_{(i,j)}&\int_{\R^{d(N+M-1)}}L_\lambda^{(d)}(P_{ij}, \what\bp_i, \what\bk_j)|\what{\xi_{ij}}(
					P_{ij}, \what \bp_i, \what\bk_j)|^2\,dP_{ij}\,d\what \bp_i \, d\what\bk_j\\
				\label{eqde.Toff}	T^{\rm{off}}_\lambda[\xi]:=-\sum_{(i,j)\neq (l,m)}&\int_{\R^{d(N+M)}}\frac{d\bp_N\,d\bk_M}{(2\pi)^d} G_\lambda(\bp_N,\bk_M) \what{\xi}^\ast_{ij}(P_{ij}, \hat{\bm p}_{i},\hat{\bk}_j) \hat{\xi}_{lm}(P_{lm},\hat{\bp}_l,\hat{\bk}_m)\\
				\label{eqdef.L}	\MoveEqLeft[8.65]
					L_\lambda(P_{ij},\what\bp_i, \what\bk_j):=\left(\frac{|P_{ij}|^2}{2}+\sum_{l\neq i}|p_l|^2+\sum_{m\neq j}|k_m|^2+\lambda\right)^{1/2},
					\quad
										L_\lambda^{(d)}=\begin{cases}
						\ln \dfrac{L_\lambda^2}{B} &(d=2)\\[1em]
						\dfrac{L_\lambda}{\sqrt{2} } &(d=3).
					\end{cases}
					\end{align}
					In three dimensions, the parameter $\alpha^{-1} $ is proportional to the scattering length and thus $\alpha=0$ corresponds to the unitary limit.
				In two dimensions, $B>0$ is a fixed constant and $E_B=-Be^{\alpha}$ is the two-body ground state energy (see~\cite{GL2018, GH2022}).
				In Sections~\ref{sect.NM} and~\ref{sect.NM2}, we directly construct $T_\mu$ by taking the continuum limit of a lattice model.

					It should be mentioned that the decomposition $\psi=\phi_\lambda +G_\lambda \xi$ is unique since $G_\lambda \xi\in \mathcal{H}\cap H^1(\R^{d(N+M)})$ implies $\xi=0$.
					Moreover, $F_\alpha[\psi]$ is independent of $\lambda$ by the resolvent identity.

					Our main results are as follows.
						\begin{theorem}[Stability of $N+M$ systems in Three Dimensions]
						\label{thm.NM}
						For all $\psi\in D(F_\alpha)$ we have
						\[
						F_\alpha[\psi]
						\ge
						\begin{cases}
							0 & (\alpha\le 0)\\
							-4\alpha^2\dfrac{ NM}{N+M}\|\psi\|^2&(\alpha>0).
						\end{cases}
						\]
					\end{theorem}
					In two dimensions, the result is
					\begin{theorem}[Stability of $N+M$ systems in Two Dimensions]
						\label{thm.NM2D}
						For all $\psi\in D(F_\alpha)$ we have
						\[
						F_\alpha[\psi]
						\ge
						- Be^\alpha \sqrt{NM}\|\psi\|_2^2.
						\]
					\end{theorem}

					\begin{remark}
					In three dimensions, let $H_\alpha$ denote the symmetric STM operator associated with $F_\alpha$.
					Since $D(H_\alpha)\subset D(F_\alpha)$ and $F_\alpha[\psi]=\<\psi,H_\alpha\psi\>$, Theorem~\ref{thm.NM} gives the same lower bound for $H_\alpha$ and its Friedrichs extension~\cite{FDTA}.
					In two dimensions, a self-adjoint operator associated with the closed quadratic form was already constructed in~\cite{GH2022}.
					However, the magnitude of their lower bound grows exponentially in $NM$.
					\end{remark}

					In general, this kind of stability is closely related to the thermodynamic limit~\cite{Ruelle}.
					Let $\Lambda\subset \R^3$ be a bounded open box and let $E_\Lambda^D(N,M;\alpha)$ be the ground state energy associated with $F_\alpha$ with Dirichlet boundary conditions on $\partial \Lambda$, namely
					\begin{align}
						D(F_\Lambda^D)&:=\left\{\psi \in D(F_\alpha)\colon \mathrm{supp}\, \psi \subset \overline{\Lambda}^{N+M}\right\}\\
						E_\Lambda^D(N,M;\alpha)&:=\inf\left\{
						F_\alpha[\psi]\colon \psi \in D(F_\Lambda^D) ,\|\psi\|_2=1
						\right\}.
					\end{align}
					Then we have the following theorem.

						\begin{theorem}[Thermodynamic Limit in Three Dimensions]
						\label{thm.thelim}
						Let $\Lambda=(0,L)^3$.
						Fix positive constants $\rho_\uparrow, \rho_\downarrow>0$.
						Let $N_L, M_L\in\Z_{>0}$ be sequences of positive integers satisfying
						\[
						\lim_{L\to\infty}\frac{N_L}{L^3}= \rho_\uparrow,\quad \lim_{L\to\infty}\frac{M_L}{L^3} = \rho_\downarrow.
						\]
						Then, there exists a finite $E_\alpha(\rho_\uparrow, \rho_\downarrow)$ such that
						\[
						E_\alpha(\rho_\uparrow, \rho_\downarrow)=\lim_{L\to \infty}\frac{E_\Lambda^D(N_L,M_L;\alpha)}{L^3},
						\]
						where the limit is independent of the choice of sequences.
						In particular, with $c_{\rm TF}=\frac{3}{5}(6\pi^2)^{2/3}$,
						\[
						c_\mathrm{TF}\left(\rho^{5/3}_\uparrow+\rho^{5/3}_\downarrow\right)
						\ge
						E_\alpha(\rho_\uparrow, \rho_\downarrow)
						\ge
						\begin{cases}
							0 & (\alpha\le 0)\\[1em]
							-4\alpha^2\dfrac{\rho_\uparrow \rho_\downarrow}{\rho_\uparrow+\rho_\downarrow} &(\alpha>0).
						\end{cases}
						\]
					\end{theorem}

					\begin{cor}
						\label{cor.therlim}
						For $\alpha>0$, we have
						\begin{equation}
							\label{eqcor.low}
						E_\alpha(\rho,\rho)=-2\alpha^2 \rho+O\left(\rho^{5/3}\right)
						\end{equation}
						in the low-density limit $\rho \to 0$.
						In particular, $E_\alpha(\rho,\rho)<0<2c_{\rm TF}\rho^{5/3}$ for sufficiently small $\rho$ and
						\[
						\lim_{\rho \searrow 0}\frac{E_{\alpha}(\rho,\rho)}{2 \rho}=-\alpha^2.
						\]
						Moreover, if we define
						\[
						E_{\rm GS}(N,M;\alpha):=\inf\{F_\alpha[\psi]\colon \psi\in D(F_\alpha),\;\|\psi\|_2=1\},
						\]
						then we have $E_{\rm GS}(N,N;\alpha) =NE_{\rm GS}(1,1;\alpha)=-2N\alpha^2$ for any $N\ge 1$.
						\end{cor}

						\begin{remark}
						This also implies that the lower bound in Theorem~\ref{thm.NM} is sharp for $N=M$, $\alpha>0$.
						In other words, the ground state energy of the $N+N$ system is exactly $N$ times the two-body bound state energy.
						On the other hand, our approach is restricted to equal masses, whereas Moser--Seiringer~\cite{MS2017,MS2018} also treated unequal masses in the $N+1$ and $2+2$ systems.
						In addition, for the $N+1$ system in a box, they also obtained in~\cite{MS2019} a lower bound that retains the ground state energy of the free Fermi gas up to an $O(1)$ correction at fixed density.
						Our stability bound does not yield such an estimate.
						\end{remark}

					The present paper is organized as follows.
					We give a proof of stability for the lattice Hamiltonian in Section~\ref{sect.lattice}.
					There Lieb's spin-reflection positivity is essential.
					In Section~\ref{sect.NM}, we prove stability in three dimensions by passing to the continuum limit.
					This construction also gives a derivation of the charge form $T_\mu$ from the lattice model.
					Then we adapt this argument to the two-dimensional model in Section~\ref{sect.NM2}.
					In general, the subadditivity of the energy plays an important role in establishing the thermodynamic limit~\cite{Ruelle}.
					Section~\ref{sect.subadd} is devoted to the proof of the subadditivity.
					To establish the result, localization by constructing a partition of unity is crucial.
					Finally, we prove the existence of the thermodynamic limit and Corollary~\ref{cor.therlim} in Section~\ref{sect.thermolim}.

	\section{Stability of a Lattice Model with an On-Site Interaction}
	\label{sect.lattice}
	In this section, we prove stability of the  lattice Hamiltonian in arbitrary dimension $d\ge 1$.
	First, we consider the case $N=M$.
	Let $\Z_a^d:=a\Z^d=\{ax\colon x=(x_1,\dots,x_d) \in \Z^d\}$ with lattice spacing $a>0$ and $\mathcal{H}_a:=\ell^2(\Z_a^d)=\{u=\{u(x)\}_{x\in \Z_a^d}\colon u(x)\in \C,\; \|u\|_{\mathcal{H}_a}<\infty\}$ where
	\[
	\<u,v\>_{\mathcal{H}_a}:=a^d\sum_{x\in \Z_a^d}u(x)^\ast v(x),\quad
	\|u\|_{\mathcal{H}_a}^2:=\<u,u\>_{\mathcal{H}_a}.
	\]
	The lattice Laplacian is given by
	\[
	(-\Delta_a u)(x):=\frac{1}{a^2}\sum_{|x-y|=a}\left(u(x)-u(y)\right),
	\]
	and the kernel of $G_\lambda^a=(-\Delta_a+\lambda)^{-1}$ is defined by
	\begin{align*}
	G_\lambda^a(x,y)&=\frac{1}{(2\pi)^d}\int_{\mathcal{B}_a}\,dp\frac{e^{ip\cdot(x-y)}}{E_a(p)+\lambda},\quad \mathcal{B}_a:=\left(-\frac{\pi}{a},\frac{\pi}{a}\right)^d,\\ E_a(p)&:=\frac{2}{a^2}\sum_{\nu=1}^d\left(1-\cos(p_\nu a)\right).
	\end{align*}
	Namely, the resolvent acts as
	\[
	\left(G_\lambda^a u\right)(x)=a^d\sum_{y\in \Z_a^d}G_\lambda^a(x,y)u(y).
	\]
	The Hilbert space in the $n+m$ sector is
	\[\mathcal{H}_a^{(n,m)}:=\left(\bigwedge^n \mathcal{H}_a \right) \otimes \left(\bigwedge^m \mathcal{H}_a \right).
	\]
	We shall use the Fock space representation of this sector.
	Let $c_{x\sigma}^\dagger$ and $c_{x\sigma}$ be the fermion creation and annihilation operators obeying the anticommutation relations
	\begin{align}
	\{c_{x\sigma}^\dagger, c_{y\sigma'}\}&:=c_{x\sigma}^\dagger c_{y\sigma'} +c_{y\sigma'} c_{x\sigma}^\dagger
	=\delta_{xy}\delta_{\sigma \sigma'},\\
	\{c_{x\sigma}^\dagger, c_{y\sigma'}^\dagger\}&=0=\{c_{x\sigma}, c_{y\sigma'}\}.
	\end{align}
	From now on, we consider the attractive Hubbard model defined by
	\begin{equation}
		\label{eqdef.lattice}
		\begin{split}
		H_a&:=H_\mathrm{hop} +H_\mathrm{int},\\
		H_\mathrm{hop}:=\sum_{\sigma=\uparrow,\downarrow}\sum_{x,y\in\Z_a^d}&t_{xy}c_{x\sigma}^\dagger c_{y\sigma},\qquad
		H_\mathrm{int}:=-U\sum_{x\in \Z_a^d}n_{x\uparrow}n_{x\downarrow},
		\end{split}
		\end{equation}
		where $n_{x\sigma}:=c^\dagger_{x\sigma}c_{x\sigma}$ denotes the number operator, and $t_{xy}:=(-\Delta_a)_{xy}=\<e_x| -\Delta_a|e_y\>_{\mathcal{H}_a}$ is a matrix element of the lattice Laplacian, where $e_x(y)=a^{-d/2}\delta_{xy}$.
		Here $U\ge 0$ is the strength of on-site attraction.
		The full Fock space is
		\[
		\mathcal{F}_a:=\mathcal{F}\left(\mathcal{H}_a \otimes \C^2\right)\simeq \bigoplus_{n,m\ge 0} \mathcal{H}_a^{(n,m)}.
		\]
		Moreover, we denote the restriction of $H_a$ to the $N+N$ sector by $H_a^{(N,N)}$.
		Our first result is the following.

		\begin{proposition}[Stability of the Lattice Hamiltonian]
			\label{prop.LatNNstab}
			Let $G_{xy}:=a^dG_\lambda^a(x,y)$ be the matrix element of $G_\lambda^a$.
			For any $a>0$, $\lambda>0$, if $0\le U G_{xx}\le 2$, then we have $H_a^{(N,N)}\ge -2N\lambda$ on $\mathcal{H}_a^{(N,N)}$.
			\end{proposition}

			\begin{proof}
				The proof relies on Lieb's spin-reflection positivity argument developed in~\cite{Lieb1989}.
				See also~\cite[Ch.~10]{TasakiBook}.
				We introduce a finite-volume version of $H_a$ as follows.
				Let $\Lambda:=(\Z_a/(2L \Z_a))^d$ be the torus for a positive integer $L>0$ and let $\Delta_a^{(\Lambda)}$ denote the periodic Laplacian on $\Lambda$.
				The corresponding Hamiltonian is given by
				\begin{equation}
				\begin{split}
					H_a^{(\Lambda)}&:=H_\mathrm{hop}^{(\Lambda)} +H_\mathrm{int}^{(\Lambda)},\\
					H_\mathrm{hop}^{(\Lambda)}:=\sum_{\sigma=\uparrow,\downarrow}\sum_{x,y\in\Lambda}&t_{xy}^{(\Lambda)}c_{x\sigma}^\dagger c_{y\sigma},\qquad
					H_\mathrm{int}^{(\Lambda)}:=-U\sum_{x\in \Lambda}n_{x\uparrow}n_{x\downarrow},
				\end{split}
				\end{equation}
				where $t_{xy}^{(\Lambda)}=(-\Delta_a^{(\Lambda)})_{xy}$.
				The Fock space is $\mathcal{F}_\Lambda=\bigoplus_{n=0}^{2|\Lambda|} \bigwedge^n \mathcal{H}_\Lambda$, where $\mathcal{H}_\Lambda:=\ell^2(\Lambda)\otimes \C^2$.
				To employ the spin-reflection positivity, we fix an ordering of sites on $\Lambda$.
				Let $A=\{x_1,\dots,x_N\}$ and $B=\{y_1,\dots,y_N\}$ be subsets of $\Lambda$ with $x_1<x_2<\cdots<x_N$ and $y_1<y_2<\cdots<y_N$.
				For such $A$ and $B$, define
				\[
				\psi_A
				:=
				c^\dagger_{x_1}c^\dagger_{x_2}\cdots c^\dagger_{x_N}|0\>,
				\quad
				\psi_B
				:=
				c^\dagger_{y_1}c^\dagger_{y_2}\cdots c^\dagger_{y_N}|0\>,
				\]
				where $c_x$ and $c_x^\dagger$ stand for the fermion operators on the single-species Fock space, and $|0\rangle$ denotes the fermionic vacuum in the respective Fock space.
				Now we introduce a basis state $\psi_{AB}$ for each pair $(A,B)$ by
				\[
				\psi_{AB}:=\psi_A\otimes \psi_B=\left(\prod_{x\in A}c^\dagger_{x\uparrow}\right)\left(\prod_{y\in B}c^\dagger_{y\downarrow}\right)|0\rangle.
				\]
				For any state $\psi$ in the $N+N$ sector $\mathcal{F}_\Lambda^{(N,N)}$, we may write
				\[
				\psi=\sum_{|A|=|B|=N} W_{AB} \psi_{AB}
				\]
				with coefficient matrix $W=(W_{AB})_{AB}$, where $W_{AB} \in \C$.
				Then the hopping matrix $K$ for $N$ spinless fermions is
				\[
				K_{AB}=\left\<\psi_A,\sum_{x,y\in\Lambda}t_{xy}^{(\Lambda)}c_x^\dagger c_y \psi_B\right\>.
				\]
				Here $K$ is a real and symmetric matrix since so is $(t_{xy}^{(\Lambda)})_{xy}$.
				We also define the number operator by $n_x=c_x^\dagger c_x$.
				Similarly, for the matrix with elements $(L_x)_{AB}=\<\psi_A,n_x \psi_B\>$, the interaction energy becomes
				\[
				\left\<\psi, H_{\rm int}^{(\Lambda)}\psi\right\>
				=-U\sum_{x\in\Lambda} \tr \left(W^\dagger L_xWL_x\right).
				\]
				Hence the Schr\"odinger equation $H_a^{(\Lambda)}\psi=E\psi$ has the matrix form
				\begin{equation}
					\label{eq.Weq}
				Q_a^{(\Lambda)}(W)
				:=
				KW +WK
				-U\sum_{x\in\Lambda}L_x WL_x
				=EW.
				\end{equation}
				For eigenvalue problems, we may assume $W=W^\dagger$ due to the decompositions $W_+=W+W^\dagger$ and $W_-=i(W-W^\dagger)$ since $Q_a^{(\Lambda)}(W^\dagger)=Q_a^{(\Lambda)}(W)^\dagger$.
				Hence for such a $W=W^\dagger$, the energy is
				\[
				E(W):=
				2\tr (KW^2)-U\sum_{x\in \Lambda} \tr \left(WL_xWL_x\right)=\left\<\psi, H_a^{(\Lambda)}\psi\right\>.
				\]
				Now we write $W=\sum_{j\ge 1} \lambda_j |w_j\>\<w_j|$ and then
				\begin{align*}
					 \tr \left(WL_xWL_x\right)
					 &=\sum_{j\ge 1} \lambda_j \<L_x w_j,WL_x w_j\>\\
					 &=
					 \sum_{i,j\ge 1} \lambda_i \lambda_j \left|\< w_i,L_x w_j\>\right|^2
					 \\ &\le
					 \tr \left(|W|L_x|W|L_x\right)
					\end{align*}
					where we have used $|W|=\sum_{j\ge 1} |\lambda_j| |w_j\>\<w_j|$.
					Hence $E(W)\ge E(|W|)$ follows.
					Using this, we assume $\psi$ is a normalized ground state with $W\ge0$ satisfying $E(W)=E^{(\Lambda)}_{\rm GS}$.

					For the proof, it suffices to find a positive definite matrix $X$ satisfying
					\[
					Q^{(\Lambda)}_a(X)\ge -2N\lambda X.
					\]
					To do this, we note that the kernel of $(-\Delta_a^{(\Lambda)}+\lambda)^{-1}$ is given by
					\[
					G_\lambda^{(\Lambda)}(x,y)=\frac{1}{a^d|\Lambda|}\sum_{p\in\Lambda^\ast}\frac{e^{ip\cdot(x-y)}}{E_a(p)+\lambda}
					\]
					where $\Lambda^\ast=\{p=(p_1,\dots,p_d)\in \R^d\colon p_i=n_i\pi/(aL),\; n_i=-L+1,\dots,L\}$ stands for the dual lattice of $\Lambda$.
					Let $G_{xy}^{(\Lambda)}(\lambda):=a^d G_\lambda^{(\Lambda)}(x,y)$ be the matrix element.
					On the spinless $n$-particle sector, let  $G_n:=\bigwedge^n G$ with $G_0=1$, where $G:=(-\Delta_a^{(\Lambda)}+\lambda)^{-1}$.
					For $\phi \in \ell^2(\Lambda)$, we define the smeared creation and annihilation operators by
					\[
					C^\dagger(\phi):=a^{d/2}\sum_{x\in\Lambda}\phi(x)c_x^\dagger,\quad C(\phi):=a^{d/2}\sum_{x\in\Lambda} \phi(x)^\ast c_x,
					\quad
					e_x(y)=a^{-d/2}\delta_{xy}.
					\]
					Then $C(e_x)=c_x$ and $C^\dagger(Ge_x)=\sum_{y\in\Lambda} G_{yx}^{(\Lambda)}c_y^\dagger$.
					For $\Phi=c_{x_1}^\dagger \cdots c_{x_N}^\dagger |0\>$ we can write $$G_N \Phi =C^\dagger(G e_{x_1})\cdots C^\dagger(G e_{x_N})|0\> \quad (x_1<\cdots<x_N).$$
					Using $\{-\Delta_a^{(\Lambda)}, G\}=2-2\lambda G$, we see that
					\[
					\left\{
					\sum_{x,y\in\Lambda}t_{xy}^{(\Lambda)}c_x^\dagger c_y , G_N
					\right\}
					=2\sum_{x\in \Lambda} c_x^\dagger G_{N-1}c_x -2N\lambda G_N.
					\]
					A simple calculation shows $c_xG_N=G_{N-1}C(Ge_x)$ and $G_{N-1}c_x^\dagger =C^\dagger (Ge_x)G_{N-2}$ for $N\ge 2$.
					For $N=1$, we use $c_x G_1c_x^\dagger=G_{xx}^{(\Lambda)}$.
					Using the matrix representation in~\eqref{eq.Weq}, we infer that
					\begin{equation}
						\begin{split}
							Q^{(\Lambda)}_a(G_N)
							&=2\sum_{x\in \Lambda} c_x^\dagger G_{N-1}c_x-2N\lambda G_N-U\sum_{x\in \Lambda}c_x^\dagger c_x G_N c_x^\dagger c_x\\
							&=2\sum_{x\in \Lambda} c_x^\dagger G_{N-1}c_x-2N\lambda G_N\\
							&\quad -U\sum_{x\in \Lambda} c_x^\dagger \left[G_{xx}^{(\Lambda)} G_{N-1}-C^\dagger(Ge_x)G_{N-2} C(Ge_x)\right]c_x\\
							&\ge
							\sum_{x\in\Lambda}\left(2-UG_{xx}^{(\Lambda)}\right) c_x^\dagger G_{N-1}c_x -2N\lambda G_N\\
							&\ge
							 -2N \lambda G_N
							\end{split}
							\end{equation}
							provided $UG^{(\Lambda)}_{xx}(\lambda)\le 2$.
							Since $W\ge 0$, we have
							\begin{align*}
								E_{\rm GS}^{(\Lambda)}\tr(WG_N)&=
								\tr\left(WQ_a^{(\Lambda)} (G_N)\right)\\
								&=
								\sum_{j\ge 1} \left\< W^{1/2} \phi_j,Q_a^{(\Lambda)}(G_N) W^{1/2}\phi_j\right\>\\
								&\ge -2N\lambda  \tr (WG_N),
								\end{align*}
								 which shows $E_{\rm GS}^{(\Lambda)}\ge -2N \lambda$ from $\tr(WG_N)>0$.

								 Passing to the infinite-volume limit, we can obtain the desired result.
								 Indeed, it is well known that as $L\to \infty$
								 \[
								 G_{xx}^{(\Lambda)}
								 \to
								 I_a(\lambda):=a^d\int_{\mathcal{B}_a}\frac{dp}{(2\pi)^d} \frac{1}{E_a(p)+\lambda}.
								 \]
								 Fix $\lambda >0$ and $0\le U\le 2/I_a(\lambda)$.
								 For $\mu>\lambda$, we have already obtained $E_{\rm GS}^{(\Lambda)}\ge -2N \mu$ with $L$ sufficiently large by $I_a(\mu)<I_a(\lambda)$.
								 Since the space of states with finite supports is dense in $ \mathcal{H}_a^{(N,N)}$, we see that for any normalized state $\psi \in \mathcal{H}_a^{(N,N)}$
								 \[
								 \left\<\psi, H_a^{(N,N)}\psi\right\> \ge -2 N \mu.
								 \]
								 Taking $\mu \searrow \lambda$ proves the proposition.
				\end{proof}

				We extend our stability result of the lattice $N+N$ systems to $N+M$ ones.
				Now we consider the restriction of $H_a$ in \eqref{eqdef.lattice} to the $N+M$ sector, and denote it by $H_a^{(N,M)}$.
				We also denote its finite-volume version by $H_{N,M}^{(\Lambda)}$.
				Similarly to~\eqref{eq.Weq}, the energy of a state with matrix $W$ is given by
				\[
				E_{N,M,U}(W)
				=\tr\left(K_N WW^\dagger\right) +\tr\left(K_M W^\dagger W\right)
				-U\sum_{x\in \Lambda}\tr \left(W^\dagger L_x^{(N)} WL_x^{(M)}\right),
				\]
				where $W=(W_{AB})_{AB} \colon \bigwedge^M \C^{|\Lambda|}\to \bigwedge^N \C^{|\Lambda|}$ and
				\begin{align*}
					K_N&:=\sum_{x,y\in\Lambda}t_{xy}^{(\Lambda)}c_{x}^\dagger c_{y}\Big|_{\bigwedge^N \C^{|\Lambda|}},\quad
					K_M:=\sum_{x,y\in\Lambda}t_{xy}^{(\Lambda)}c_{x}^\dagger c_{y}\Big|_{\bigwedge^M \C^{|\Lambda|}}\\
					L_x^{(N)}&:=n_x\big|_{\bigwedge^N \C^{|\Lambda|}},\quad L_x^{(M)}:=n_x\big|_{\bigwedge^M \C^{|\Lambda|}}.
				\end{align*}
				We shall prove the extension of Proposition~\ref{prop.LatNNstab}.
				The next proposition reduces the $N+M$ problem to $N+N$ plus $M+M$ systems.
				\begin{proposition}
					\label{prop.NMlatt}
					Let $A:=(WW^\dagger)^{1/2}$ and $B:=(W^\dagger W)^{1/2}$.
					Then for all $s, U> 0$, we have
					\[
					E_{N,M,U}(W)\ge \frac{1}{2}E_{N,N,sU}(A)+\frac{1}{2}E_{M,M, U/s}(B).
					\]
				\end{proposition}
				\begin{proof}
					Let $W=\sum_n \mu_n|\phi_n\>\<\psi_n|$ be the singular value decomposition of $W$ with $\phi_n \in \bigwedge^N \C^{|\Lambda|} $ and $\psi_n \in \bigwedge^M \C^{|\Lambda|} $.
					Then we see
					\[
					\tr \left(W^\dagger L_x^{(N)} WL_x^{(M)}\right)
					=\sum_{n,m}\mu_n \mu_m {\<\psi_n, L_x^{(M)}\psi_m\>}^\ast\<\phi_n, L_x^{(N)}\phi_m\>.
					\]
					Since $2\mathrm{Re} \, ({w^\ast}z)\le s|z|^2+s^{-1}|w|^2$ for any $z,w \in \C$ and $s>0$, we obtain
					\[
					2\tr \left(W^\dagger L_x^{(N)} WL_x^{(M)}\right)
					\le s\tr \left(A L_x^{(N)} AL_x^{(N)}\right)+s^{-1}\tr \left(B L_x^{(M)} BL_x^{(M)}\right).
					\]
					Combining this with
					\[
					\tr\left(K_N WW^\dagger\right) +\tr\left(K_M W^\dagger W\right)
					=
					\frac{1}{2}\left[E_{N,N,0}(A) +E_{M,M,0}(B)\right],
					\]
					we conclude the proof.
				\end{proof}

				\begin{cor}
					\label{cor.NM}
					For any $\mu,\kappa>0$, it follows that
					\[
					H_a^{(N,M)}\ge -N\mu-M\kappa
					\]
					for $U=2(I_a (\mu)I_a(\kappa))^{-1/2}$.
				\end{cor}
				\begin{proof}
					Choose $s=\sqrt{I_a(\kappa) /I_a(\mu)}$ in Proposition~\ref{prop.NMlatt}.
					For any $\epsilon>0$, we have $H_{N,M}^{(\Lambda)}\ge -N(\mu+\epsilon)-M(\kappa+\epsilon)$ for all sufficiently large $L$.
			Taking $L\to \infty$ and then $\epsilon \to 0$ leads to the desired result.
				\end{proof}

				\section{Stability in Three Dimensions}
				\label{sect.NM}
				In this section, we will prove the  stability of $N+M$ systems by taking the continuum limit $a\searrow0$ in the quadratic form of $H_a^{(N,M)}$.
				First, we shall derive the charge form $T_\mu[\xi]$ from the lattice model in the continuum limit in Proposition~\ref{prop.conlim} below.
				We then use the lattice stability bound to prove Theorem~\ref{thm.NM}.

				Let $\Gamma_{ij}:=\{(\bx_N,\by_M)\in\R^{3(N+M)}\colon x_i=y_j\}$ be the coalescent set for $1\le i\le N,\ 1\le j\le M$.
				We define
				\[
				\mathcal{S}:=\left\{
				\xi=(\xi_{ij}) \in \bigoplus_{(i,j)} L^2(\Gamma_{ij}, d\mu)\colon
				\what{\xi_{ij}}\in C_c^\infty(\R^{3(N+M-1)}),\quad \what\xi_{ij}=(-1)^{i+j} \what\xi_{11}
				\right\},
				\]
				where $d\mu=dR\,d\what \bx_i\,d\what \by_j$, and $\what \xi_{ij}$ is antisymmetric under permutations of $\hat{\bp}_i$ and of $\hat{\bk}_j$.
				Then $\mathcal{S}$ is dense in the subspace of $\bigoplus_{(i,j)}H^{1/2}$ with the desired antisymmetry.
				For $\psi\in\mathcal{H}_a^{(N,M)}$, the trace operator ${T}_a(i,j)$ with respect to $x_i=y_j$ is defined by
				\[
				\left(T_a(i,j)\psi\right)(R, \what\bx_i,\what \by_j):=a^{3/2}\psi(\bx_N,\by_M)\Big|_{x_i=y_j=R},
				\]
				and for $\Gamma_{ij}^a:=\Gamma_{ij}\cap(\Z_a^3)^{N+M}$
				\[
				\|T_a(i,j)\psi\|_{\ell^2(\Gamma_{ij}^a)}^2=a^{3(N+M)}\sum_{(\bx_N,\by_M)\in \Gamma_{ij}^a}|\psi(\bx_N,\by_M)|^2 .
				\]
				We also define $T_a \psi:=(T_a(i,j) \psi)_{(i,j)}$ and
				\[
				\|T_a\psi\|_{\ell^2(\Gamma_a)}^2:=\sum_{(i,j)}\|T_a(i,j)\psi\|_{\ell^2(\Gamma_{ij}^a)}^2=\left(a^{3(N+M)}\sum_{(i,j)}\sum_{(\bx_N,\by_M)\in \Gamma_{ij}^a} |\psi(\bx_N,\by_M)|^2\right),
				\]
				where $\Gamma_a =\bigsqcup_{(i,j)}\Gamma_{ij}^a$.
				Since
				\[
				\sum_{(i,j)}\mathbbm{1}_{\Gamma_{ij}^a}=\sum_{z\in \Z_a^3}\left(\sum_{i=1}^N\mathbbm{1}_{\{x_i=z\}}  \right)\left(\sum_{j=1}^M\mathbbm{1}_{\{y_j=z\}}  \right)
				=\sum_{z\in\Z_a^3}n_{z\uparrow}n_{z\downarrow},
				\]
				we see
				\[
				\< \psi,H_{\rm int} \psi\>_{\mathcal{H}_a^{(N,M)}}
				=-U\|T_a\psi\|_{\ell^2(\Gamma_a)}^2.
				\]
				Therefore, the lattice Hamiltonian $H_a$ can be rewritten as
				\[
				H_a(U):=H_{\rm hop}-UT_a^\dagger T_a.
				\]
				It is easy to see that
				\begin{align*}
					\left(\mathcal{F}_{i,j}T_a(i,j)f\right)(R, \what \bp_{i},\what\bk_j)
					&:=
					\frac{a^{3/2}}{(2\pi)^3}\int_{\mathcal{B}_a\times \mathcal{B}_a}\, dp_i\,dk_j e^{i(p_i+k_j)\cdot R}\what f(\bp_N,\bk_M)\\
					&=
					a^{3/2}\int_{\mathcal{B}_a}\frac{dp}{(2\pi)^{3/2}}\,e^{ip\cdot R} \int_{\mathcal{B}_a}\, \frac{dq}{(2\pi)^{3/2}}\what f(\bp_N,\bk_M)\Big|_{p_i=q,k_j=p-q},
					\end{align*}
					where $\mathcal{F}_{i,j}$ denotes the Fourier transform in all variables except $R$.
					Thus
					\[
					\left(\what{T_a(i,j)f}\right)(P,\what\bp_i,\what\bk_j)
					=a^{3/2} \int_{\mathcal{B}_a}\, \frac{dq}{(2\pi)^{3/2}}\what f(\bp_N,\bk_M)\Big|_{p_i=q, k_j=P-q}.
					\]
					For $\xi \in \mathcal{S}$, let $\xi_{ij}^a:=\xi_{ij}|_{\Gamma^a_{ij}}$.
					Then
					\begin{align*}
						\left(\what{T_a^\dagger\xi^a}\right)(\bp_N,\bk_M)
						=\frac{a^{3/2}}{(2\pi)^{3/2}}{\sum_{(i,j)}\what{\xi^a_{ij}}(P_{ij},\what\bp_i,\what\bk_j)}.
						\end{align*}
						Hence we infer that
						\[
						\mathcal{F}\left[\left(H_{\rm hop}+\mu\right)^{-1}
						T_a^\dagger \xi^a\right](\bp_N,\bk_M)
						=\frac{a^{3/2}}{(2\pi)^{3/2}}\sum_{(i,j)}\frac{\what{\xi^a_{ij}}(P_{ij},\what\bp_i,\what\bk_j)}{\sum_{l=1}^NE_a(p_l)+\sum_{m=1}^ME_a(k_m)+\mu}.
						\]
						Then we introduce
						\begin{equation}
							\label{eq.Tdef}
						T_\mu^a:=\frac{1}{a^3}\left[\frac{I_a(0)}{2} -T_a(H_{\rm hop}+\mu)^{-1} T_a^\dagger\right].
						\end{equation}
						Our task is to prove the next proposition.
						\begin{proposition}
							\label{prop.conlim}
							For all $\mu>0$ and all $\xi \in \mathcal{S}$, we have
							\[
							\lim_{a\searrow 0}\<\xi^a,T_\mu^a \xi^a\>_{\ell^2(\Gamma_a)} = T_\mu[\xi].
							\]
							\end{proposition}
							\begin{proof}[Proof of Proposition~\ref{prop.conlim}]
								It should be noted that $[T^a_\mu]_{\tau \tau'}$ is regarded as the block obtained from~\eqref{eq.Tdef} without  antisymmetry.
								This is justified by the fact that for $\xi \in \mathcal{S}$
								\[
								T_a^\dagger \xi^a =P_{\rm as}\sum_{(i,j)}T_a(i,j)^\dagger \xi_{ij}^a=\sum_{(i,j)}T_a(i,j)^\dagger \xi_{ij}^a,
								\]
								where $P_{\rm as}$ denotes the orthogonal projection onto $\mathcal{H}_a^{(N,M)}$.
						For fixed $\tau=(i,j)$, the diagonal part is
						\begin{align*}
						\left[T^a_\mu\right]_{\tau \tau}
						=\frac{I_a(0)}{2a^3}-\int_{\mathcal{B}_a}\frac{dq}{(2\pi)^3}\left(E_a(q)+E_a(P-q)+\widetilde E_a({\bm P})+\mu\right)^{-1},
						\end{align*}
						where we have defined
						\[
						\widetilde E_a({\bm P}):=\sum_{l\neq i}^NE_a(p_l)+\sum_{m\neq j}^ME_a(k_m).
						\]
						We shall take $a\searrow0$ in this equation.
						After translation $q\to q+P/2$, we get the integrand
						\begin{equation}
							\label{eq.integE_a}
						F(q):=\frac{1}{2E_a(q)}-\left(E_a\left(\frac{P}{2}+q\right)+E_a\left(\frac{P}{2}-q\right)+\widetilde E_a({\bm P})+\mu\right)^{-1}.
						\end{equation}
						Since $4|q|^2/\pi^2\le E_a(q)\le |q|^2$ and
						\[
					\left|E_a\left(\frac{P}{2}+q\right)+E_a\left(\frac{P}{2}-q\right)-2E_a(q)\right|
						\le\frac{P^2}{2},
						\]
						we see that the integrand~\eqref{eq.integE_a} is bounded by $C/q^4$.
						Hence we have
						\[
						\int_{\mathcal{B}_a\cap\{|q|>r\}}\left|  F(q)\right|\,dq\le Cr^{-1}
						\]
						for large $r$.
						Similarly, we see that $|F(q)|\le C(q^{-2}+\mu)$ for small $|q|$.
						Then, as $a\searrow0$, we have
						\begin{equation}
							\label{eq.contlim}
							\begin{split}
							\int_{\mathcal{B}_a}\frac{dq}{(2\pi)^3}F(q)
							&\to
							\int_{\R^3}\frac{dq}{(2\pi)^3}\left(\frac{1}{2|q|^2}-\frac{1}{2|q|^2+\frac{P^2}{2}+\sum_{l\neq i}|p_l|^2+\sum_{m\neq j}|k_m|^2+\mu}\right)\\
							&=\frac{1}{8\sqrt{2}\pi}\sqrt{\frac{P^2}{2}+\sum_{l\neq i}|p_l|^2+\sum_{m\neq j}|k_m|^2+\mu}.
							\end{split}
							\end{equation}
							Therefore, we obtain for $\xi \in \mathcal{S}$
							\[
							\lim_{a\searrow0}\sum_{\tau=(i,j)}\left\<\xi_\tau^a,\left[T^a_\mu\right]_{\tau \tau} \xi_\tau^a \right\>
							=T_\mu^{\rm diag}[\xi],
							\]
							where we have used $\mathop{\rm supp}\, \what{\xi_\tau} \subset \mathcal{B}_a^{N+M-1}$ for small $a$ and thus $\what{\xi^a_\tau}=\what{\xi_\tau}$ in $\mathcal{B}_a^{N+M-1}$.

							Next, we calculate the off-diagonal part for $\tau=(i,j)\neq \tau'=(l,m)$
							\[
						\left[T^a_\mu\right]_{\tau \tau'}=-\frac{1}{a^3}T_a(\tau)(H_{\rm hop}+\mu)^{-1}T_a(\tau')^\dagger,
							\]
							where $T_a(\tau')^\dagger$ denotes the adjoint of the trace $T_a(\tau')$ on the unrestricted space $\ell^2(\Z_a^{3(N+M)})$ as before.
							Parseval's identity yields
							\begin{align*}
							&\<\xi_{\tau}^a,T_a(\tau)\left(H_{\rm hop}+\mu\right)^{-1}T_a(\tau')^\dagger \xi^a_{\tau'}\>\\
							&=a^3\int_{\mathcal{B}_a^{N+M}}\frac{d\bp_N\,d\,\bk_M}{(2\pi)^3}\, \frac{\what \xi_{ij}^a(P_{ij},\what \bp_i,\what\bk_j)^\ast \what \xi_{lm}^a(P_{lm},\what \bp_l,\what\bk_m)}{{\sum_{l=1}^NE_a(p_l)+\sum_{m=1}^ME_a(k_m)+\mu}}.
							\end{align*}
							We deduce from the dominated convergence theorem that as $a\searrow0$
							\[
							\sum_{\tau\neq \tau'}\left< \xi^a_\tau,\left[T^a_\mu\right]_{\tau \tau'} \xi_{\tau'}^a\right\>
							\to
							T_\mu^{\rm off}[\xi].
							\]
							Consequently, we obtain
							\begin{equation}
								\left\<
								\xi^a, T_\mu^a \xi^a
								\right\>
								\to T_\mu[\xi]=T_\mu^{\rm diag}[\xi]+T_\mu^{\rm off}[\xi]
								\end{equation}
								for $\xi \in \mathcal{S}$.
								This finishes the proof of Proposition~\ref{prop.conlim}.
								\end{proof}

									\begin{proof}[Proof of Theorem~\ref{thm.NM}]
								From now on, we fix $U=2(I_a(\lambda)I_a(\kappa) )^{-1/2}$.
								Taking the Birman--Schwinger operator $K_\mu:=\sqrt{U}T_a(H_{\rm hop}+\mu)^{-1/2}$ for $\mu>0$ with $\lambda, \kappa>0$, we see
								\[
								K_\mu^\dagger K_\mu=\left(H_{\rm hop}+\mu\right)^{-1/2}UT_a^\dagger T_a\left(H_{\rm hop}+\mu\right)^{-1/2}.
								\]
								Now Corollary~\ref{cor.NM} yields
								\[
								H_{\rm hop}\ge -N\lambda -M\kappa +UT_a^\dagger T_a.
								\]
								 Hence if $\mu>N\lambda+M\kappa$, then $H_{\rm hop}+\mu\ge UT_a^\dagger T_a$.
								Moreover, this leads to $K_\mu^\dagger K_\mu \le 1$ and $K_\mu K_\mu^\dagger \le 1$, which implies that
								\[
								T_a(H_{\rm hop}+\mu)^{-1}T_a^\dagger
								\le \frac{1}{U}=\frac{\sqrt{I_a(\lambda)I_a(\kappa)}}{2}.
								\]
								Hence we infer that
								\begin{equation}
									\label{eq.LoweT}
								T_\mu^a \ge \frac{I_a(0)-\sqrt{I_a(\lambda)I_a(\kappa)}}{2a^3}
								\ge \frac{1}{2}\left[\frac{I_a(0)-I_a(\lambda)}{2a^3}+\frac{I_a(0)-I_a(\kappa)}{2a^3}\right].
								\end{equation}
								Now the dominated convergence theorem leads to
								\begin{align*}
									\frac{I_a(0)-I_a(\lambda)}{2a^3}
									&= \frac12\int_{\mathcal B_a}\frac{dq}{(2\pi)^3}
									\frac{\lambda}{E_a(q)(E_a(q)+\lambda)}
									\\
									&\to
									\frac{1}{4\pi^2}\int_0^\infty
									\frac{\lambda}{r^2+\lambda}\,dr
									= \frac{\sqrt{\lambda}}{8\pi}.
								\end{align*}
								Since $\|\xi^a\|_{\ell^2(\Gamma_a)}^2\to\|\xi\|_2^2$
								for $\xi\in\mathcal S$, we obtain from Proposition~\ref{prop.conlim}
								\begin{equation}
									\label{eq.bdT}
									T_\mu[\xi] =
									\lim_{a\searrow0}
									\langle \xi^a,T_\mu^a\xi^a\rangle_{\ell^2(\Gamma_a)}
									\ge \frac{\sqrt{\lambda}+\sqrt{\kappa}}{16\pi}\|\xi\|_2^2
								\end{equation}
								for any $\xi\in \mathcal{S}$ and $0<N\lambda+M\kappa<\mu$.
								Letting $N\lambda+M\kappa \nearrow \mu$ with $N\sqrt{\lambda}=M\sqrt{\kappa}$ yields
								\[
								T_\mu[\xi] \ge\frac{ 1}{16\pi}\sqrt{\frac{(N+M)\mu}{NM}}\|\xi\|^2
								\]
								for any $\mu>0$.
								Since $T_\mu$ is continuous in the $H^{1/2}$ norm~\cite{FDTA} and $\mathcal{S}$ is dense in the charge space, the lower bound extends to every charge obeying the symmetry conditions.
								Then we conclude for $\psi \in D(F_\alpha)$ with $\psi=\phi_\mu+G_\mu \xi$
								\begin{align*}
								F_\alpha[\psi]&=\|(H_0+\mu)^{1/2}\phi_\mu\|_2^2-\mu\|\psi\|^2_2+T_\mu[\xi] -\frac{\alpha}{8\pi} \|\xi\|^2\\
								&\ge
								- \mu\|\psi\|^2+\frac{1}{8\pi}\left(\frac{1}{2}\sqrt{\frac{(N+M)\mu}{NM}}-\alpha \right)\|\xi\|_2^2.
								\end{align*}
								If $\alpha\le 0$, we see that $F_\alpha[\psi]\ge -\mu \|\psi\|^2$, thereby $F_\alpha[\psi]\ge 0$ by letting $\mu \searrow 0$.
								For $\alpha>0$, we choose $\mu=4 \alpha^2NM/(N+M)$ and then the conclusion follows.
				\end{proof}

\section{Stability  in Two Dimensions}
\label{sect.NM2}

In this section, we prove Theorem~\ref{thm.NM2D}.
In the following, we use the same notation as in Section~\ref{sect.NM} with $d=2$, in particular, $T_a(i,j)\psi:=a\psi|_{\{x_i=y_j\}}$.
To proceed with the proof as in Section~\ref{sect.NM}, we further modify the definition of $T_\mu^a$ in~\eqref{eq.Tdef} since $I_a(0)$ diverges in two dimensions.
More precisely, we utilize the following renormalization (see~\cite[Sect.~8]{GL2019})
\[
T_\mu^a(B):=\frac{1}{a^2}\left[\frac{1}{2}I_a\left(\frac{B}{2}\right) -T_a(H_{\rm hop}+\mu)^{-1} T_a^\dagger\right],
\]
where $B>0$ is a positive constant.

Then the counterpart of $F$ in~\eqref{eq.integE_a} should read
\[
F(q)
=
\frac{1}{2E_a(q)+B} -\left(E_a\left(\frac{P}{2}+q\right)+E_a\left(\frac{P}{2}-q\right)+\widetilde E_a({\bm P})+\mu\right)^{-1}.
\]
The analogue of~\eqref{eq.contlim} is
						\begin{equation}
	\label{eq.contlim2D}
	\begin{split}
		\int_{\mathcal{B}_a}\frac{dq}{(2\pi)^2}F(q)
		&\to
		\int_{\R^2}\frac{dq}{(2\pi)^2}\left(\frac{1}{2|q|^2+B}-\frac{1}{2|q|^2+\frac{P^2}{2}+\sum_{l\neq i}|p_l|^2+\sum_{m\neq j}|k_m|^2+\mu}\right)\\
		&=\frac{1}{8\pi}\int_0^\infty \,ds\left(\frac{1}{s+B}-\frac{1}{s+\frac{P^2}{2}+\sum_{l\neq i}|p_l|^2+\sum_{m\neq j}|k_m|^2+\mu}\right)\\
		&=\frac{1}{8\pi}\ln\frac{\frac{P^2}{2}+\sum_{l\neq i}|p_l|^2+\sum_{m\neq j}|k_m|^2+\mu}{B}.
	\end{split}
\end{equation}
The convergence of the off-diagonal part follows as in the proof of Proposition~\ref{prop.conlim}.
We also write $T_{\mu}^B=T_\mu$ to emphasize the dependence on $B$.
As in \eqref{eq.LoweT}, we see that for $\lambda,\kappa>0$ obeying $N\lambda +M\kappa <\mu$
\[
T_\mu^a(B) \ge \frac{I_a(B/2)-\sqrt{I_a(\lambda)I_a(\kappa)}}{2a^2}
\ge \frac{1}{2}\left[\frac{I_a(B/2)-I_a(\lambda)}{2a^2}+\frac{I_a(B/2)-I_a(\kappa)}{2a^2}\right].
\]
Since
	\[
	\frac{I_a(B/2)-I_a(\lambda)}{2a^2}
	\to
	 \frac{1}{8\pi} \ln\frac{2\lambda}{B},
\]
the analogue of \eqref{eq.bdT} is
\begin{equation}
	\label{eq.bdT2}
	T_\mu^B[\xi] =
	\lim_{a\searrow0}
	\langle \xi^a,T_\mu^a(B)\xi^a\rangle_{\ell^2(\Gamma_a)}
	\ge \frac{1}{8\pi} \left(\ln\frac{2\sqrt{\lambda \kappa}}{B} \right)\|\xi\|_2^2
\end{equation}
for any $\xi\in \mathcal{S}$ and $0<N\lambda+M\kappa<\mu$.
Since the off-diagonal part is bounded on the direct sum of the $L^2$ charge space~\cite[Prop.~4.5]{GH2022} and $\mathcal{S}$ is dense in the subspace of $\bigoplus_{(i,j)}\mathcal{D}_2$ obeying the symmetry condition with the weighted norm introduced in~\eqref{defeq.2dcharge},
we have the same bound for all admissible charges $\xi$.
Taking $N\lambda+M\kappa\nearrow\mu$ with $N\lambda=M\kappa$,
we obtain
\[
T_\mu^B[\xi]
\ge
 \frac{1}{8\pi} \left(\ln\frac{\mu}{B\sqrt{NM}} \right)\|\xi\|_2^2.
\]
Putting it all together, we have
\begin{align*}
	F_\alpha[\psi]&=\|(H_0+\mu)^{1/2}\phi_\mu\|_2^2-\mu\|\psi\|^2_2+T^B_\mu[\xi] -\frac{\alpha}{8\pi} \|\xi\|^2\\
	&\ge
	- \mu\|\psi\|^2+\frac{1}{8\pi}\left(\ln\frac{\mu}{B\sqrt{NM}}-\alpha \right)\|\xi\|_2^2.
\end{align*}
Taking $\mu=Be^\alpha \sqrt{NM}$ yields Theorem~\ref{thm.NM2D}.\qed

\section{Subadditivity of the Energy in Three dimensions}
\label{sect.subadd}

In this section we shall prove the subadditivity of the energy for separated regions.
From now on we assume $\mathrm{supp}\, \psi \subset\overline{\Lambda}^{N+M}$, where $\Lambda$ is a bounded open box.
	Then our goal here is as follows.
	\begin{proposition}
		\label{prop.subadd}
		Fix $N_1,N_2$ and $M_1,M_2$ satisfying $N_1+N_2=N$ and $M_1+M_2=M$.
		Then for bounded open boxes $\Lambda_1, \Lambda_2 \subset \Lambda$ with $\mathrm{dist} (\overline{\Lambda_1}, \overline{\Lambda_2})>0$, we have
		\[
		E_\Lambda^D(N,M;\alpha)
		\le
		E_{\Lambda_1}^D(N_1,M_1;\alpha)+E_{\Lambda_2}^D(N_2,M_2;\alpha).
		\]
		\end{proposition}
		\subsection{Localization and IMS Formula}
		To prove Proposition~\ref{prop.subadd}, we first extend the quadratic form $F_\alpha$ to functions without antisymmetry, following~\cite[Sect.~3]{MS2019}.
		We define
		\begin{equation}
	\begin{split}
		D(\til F_\alpha)
		&:=
		\left\{\psi \in L^2(\R^{3(N+M)})\colon
		\psi=\phi_\lambda +G_\lambda \xi, \; \phi_\lambda \in  H^1(\R^{3(N+M)}),\right.
		\\
		&\qquad \xi =(\xi_{ij})\in \bigoplus_{(i,j)} H^{1/2}(\R^{3(N+M-1)})
		\big\}\\
		\til F_\alpha[\psi]&=\|(H_0+\lambda)^{1/2}\phi_\lambda\|_2^2-\lambda \|\psi\|_2^2+\til T_\lambda[\xi]-\frac{\alpha}{8\pi} {\|\xi\|_2^2},
	\end{split}
\end{equation}
where $H_0$ is understood as the free Hamiltonian on $L^2(\R^{3(N+M)})$.
Here $\til T_\lambda$ is defined by the same expressions as in~\eqref{eqdef.T}--\eqref{eqdef.L}, without symmetry conditions on the charges $\xi_{ij}$.

For fixed $\psi$, we write the unique decomposition as $\psi=\phi_\lambda^\psi+G_\lambda \xi^\psi$.
The next lemma is a first step to construct a desired localization.

\begin{lemma}
	\label{lem.Jdec}
	For a smooth bounded function $J\in C^\infty(\R^{3(N+M)})$ with bounded first and second derivatives, we define $J\xi =(J_{ij} \xi_{ij})_{i,j}$ by $J_{ij}:=J|_{\Gamma_{ij}}$, where $\Gamma_{ij}$ is defined at the beginning of Section~\ref{sect.NM}.
	Then, $\xi \mapsto [J,G_\lambda]\xi:=JG_\lambda \xi -G_\lambda J\xi$ is a bounded map from $\bigoplus_{(i,j)} L^2(\R^{3(N+M-1)})$ to $H^1(\R^{3(N+M)})$.
	In particular, we have
	\begin{align}
		\xi^{J\psi}&=J\xi^\psi\\
		\phi_\lambda^{J\psi}&=J\phi_\lambda^\psi+\left[J,G_\lambda\right] \xi^\psi,
		\end{align}
		and $J\psi \in D(\til F_\alpha)$ for any $\psi \in D(\til F_\alpha)$.
	\end{lemma}

	\begin{proof}
		The proof is essentially the same as that of~\cite[Lem.~3.1]{MS2019}, but we include it for completeness.
		 As in~\cite[Eq.~(3.15)]{MS2019},  we have $\|G_\lambda \xi_{ij}\|_{L^2(\R^{3(N+M)})} \le C\|\xi_{ij}\|_2$ (see also Eq.~\eqref{eq.Gbound} below) and
		\[
		\left[J,G_\lambda\right] \xi
		=(H_0+\lambda)^{-1} \left[H_0,J\right] G_\lambda\xi.
		\]
		See also~\cite[Eqs.~(3.14)--(3.17)]{MS2019}.
		It is easy to see that
		\[
		\left[H_0,J\right]u= -(\Delta J)u -2\nabla J \cdot \nabla u = -2\mathrm{div} (u\nabla J)+(\Delta J)u,
		\]
		and thus, by $\|\mathrm{div}  f\|_{H^{-1}}\le \|f\|_2$,
		\begin{equation}
			\label{eq.commbd}
		\left\| \left[H_0,J\right]u\right\|_{H^{-1}}\le \left(2\| \nabla J\|_\infty +\|\Delta J\|_{\infty}\right) \|u\|_2.
		\end{equation}
		Since $[H_0,J]$ is a bounded map from $L^2$ to $H^{-1}$, this proves $[J,G_\lambda]\xi \in H^1$.
		Then we have the lemma from the uniqueness of the decomposition of $J\psi$.
		\end{proof}

		\begin{cor}
			\label{cor.local}
			Suppose that $\psi \in D(\til F_\alpha)$ satisfies $\mathrm{supp}\, \psi\subset (\prod_{i=1}^N \Omega_i) \times (\prod_{j=1}^M \Lambda_j)$, where $\Omega_i,\Lambda_j \subset \R^3$.
			Then
			\[
			\mathrm{supp} \, \xi_{ij}^\psi \subset \left(\Omega_i \cap \Lambda_j\right)\times \left(\prod_{l\neq i} \Omega_l\right) \times \left(\prod_{m\neq j} \Lambda_m\right).
			\]
			\end{cor}

			\begin{proof}
				Let $X \in \Gamma_{ij} \setminus \mathrm{supp}\, \psi$.
				Choose $J \in C_c^\infty$ such that $J=1$ in a neighborhood of $X$ and $\mathrm{supp}\, J \cap \mathrm{supp}\, \psi =\varnothing$.
				Lemma~\ref{lem.Jdec} yields $J_{ij}\xi_{ij}^\psi=\xi_{ij}^{J\psi}=0$.
				Hence $\mathrm{supp}\,\xi_{ij}^\psi \subset \Gamma_{ij} \cap \mathrm{supp}\, \psi$.
				This proves the claim.
				\end{proof}

				The following representation of $\til T_\lambda[\xi]$ is also a modification of~\cite[Lem.~3.2]{MS2019}.
				\begin{lemma}
					\label{lem.repT}
					For $\xi \in \bigoplus_{(i,j)} H^{1/2}(\R^{3(N+M-1)})$, we introduce
					\[
					\mathcal{I}(\mu):=\|G_\mu \xi\|^2 -\frac{\|\xi\|^2}{16\sqrt{2\mu}\pi}.
					\]
					Then $\mathcal{I}\in L^1(\lambda, \infty)$ for any $\lambda>0$ and
					\[
					\til T_\lambda[\xi]
					=\frac{1}{8\pi}\sqrt{\frac{\lambda}{2}}\|\xi\|^2 -\int_\lambda^\infty \mathcal{I}(\mu)\,d\mu.
					\]
					\end{lemma}

					\begin{proof}
						With the change of variables $p_i\to P/2+q$ and $k_j\to P/2-q$, we obtain
						\begin{align*}
							\sum_{(i,j)}\|G_\mu \xi_{ij}\|^2
							&=
							\sum_{(i,j)}\int_{\R^{3(N+M)}}\frac{d\bp_N d\bk_M}{(2\pi)^3}G_\mu(\bp_N,\bk_M)^2|\what \xi_{ij}(P_{ij}, \what \bp_i,\what \bk_j)|^2\\
							&=\frac{1}{16\sqrt{2}\pi}
							\sum_{(i,j)}\int_{\R^{3(N+M-1)}}{dP\,d\what\bp_i\, d\what \bk_j}\frac{|\what \xi_{ij}(P, \what \bp_i,\what \bk_j)|^2}{L_\mu(P,\what\bp_i, \what\bk_j)},
							\end{align*}
							where we have used
							\[
							\frac{1}{(2\pi)^3}\int_{\R^3}\frac{dq}{(2|q|^2+A^2)^2}=\frac{1}{16\sqrt{2}\pi A}.
							\]
							This also implies
							\begin{equation}
								\label{eq.Gbound}
							\|G_\mu \xi\|^2\le NM\sum_{(i,j)}\|G_\mu \xi_{ij}\|^2\le\frac{NM}{16\sqrt{2\mu}\pi}\|\xi\|^2.
							\end{equation}
							Then
							\begin{align*}
							-&\int_\lambda^\infty d\mu\left( \sum_{(i,j)}\|G_\mu \xi_{ij}\|^2-\frac{1}{16\sqrt{2\mu}\pi}\|\xi\|^2\right)
							\\&
							=\frac{1}{8\pi\sqrt{2}}\sum_{(i,j)}\int_{\R^{3(N+M-1)}}{dP\,d\what\bp_i\, d\what \bk_j}\left(L_\lambda(P,\what\bp_i, \what\bk_j)-\sqrt{\lambda}\right){|\what \xi_{ij}(P, \what \bp_i,\what \bk_j)|^2}.
							\end{align*}
							For distinct pairs $(i,j),(l,m)$, we have
								\begin{align*}
								&\int_\lambda^\infty d\mu\, \<G_\mu \xi_{ij},G_\mu \xi_{lm} \>\\
								&=\int_\lambda^\infty d\mu\, \int_{\R^{3(N+M)}}\frac{d\bp_N d\bk_M}{(2\pi)^3}G_\mu(\bp_N,\bk_M)^2\what \xi_{ij}^\ast(P_{ij}, \what \bp_i,\what \bk_j)\what \xi_{lm}(P_{lm}, \what \bp_l,\what \bk_m)\\
								&=
								\int_{\R^{3(N+M)}}\frac{d\bp_N d\bk_M}{(2\pi)^3}G_\lambda(\bp_N,\bk_M)\what \xi_{ij}^\ast(P_{ij}, \what \bp_i,\what \bk_j)\what \xi_{lm}(P_{lm}, \what \bp_l,\what \bk_m)
							\end{align*}
							where we have used Fubini's theorem due to the integrability of the integrand for $\xi_{ij} \in H^{1/2}$; see~\cite[Eq.~(6.9)]{DFT1994}.
							This finishes the proof.
						\end{proof}

						Next, we will prove the IMS formula as in~\cite[Prop.~3.1]{MS2019}.
						\begin{proposition}[IMS formula]
							Let $J_i\in C^\infty(\R^{3(N+M)})$ be a real-valued partition of unity obeying $\sum_{i\ge 1}J_i^2=1$ (finite sum) and having bounded derivatives up to second order.
							Then we have
							\[
							\til F_\alpha[\psi]=\sum_{i\ge 1} \til F_\alpha[J_i \psi]-\sum_{i\ge 1}\|(\nabla J_i)\psi\|^2_2
							\]
							for all $\psi \in D(\til F_\alpha)$.
							\end{proposition}

							\begin{proof}
								By the polarization identity, we may extend $\til F_\alpha$ to a sesquilinear form $\til F_\alpha(\psi,\phi)$.
								It suffices to prove that for any $J$ satisfying the above assumptions
								\begin{equation}
									\label{eq.IMSsuff}
									\til F_\alpha(J^2 \psi,\psi)+\til F_\alpha(\psi,J^2\psi)-2\til F_\alpha(J \psi,J\psi)
									=
									-2\left\|(\nabla J)\psi \right\|^2.
									\end{equation}
									In fact, if so, we have
									\begin{align*}
										\til F_\alpha[\psi]
										&=\frac{1}{2}{\sum_{i\ge 1}}\left( \til F_\alpha(J_i^2 \psi,\psi)+\til F_\alpha(\psi,J_i^2\psi)\right)\\
										&=
										\sum_{i\ge 1}\til F_\alpha(J_i \psi,J_i\psi)
										-\sum_{i\ge 1}\left\|(\nabla J_i)\psi \right\|^2,
										\end{align*}
										which is the claim.
										Let $H_\lambda:= H_0+\lambda$ and let $\til T_\lambda(\xi,\eta)$ denote the corresponding sesquilinear form of $\til T_\lambda$.
									The left-hand side in~\eqref{eq.IMSsuff} is equal to
									\begin{align*}
										&\left\<\phi_\lambda^{J^2 \psi},H_\lambda \phi_\lambda^\psi  \right\>
										+\left\<\phi_\lambda^{ \psi},H_\lambda \phi_\lambda^{J^2\psi}  \right\>
										-2\left\<\phi_\lambda^{J \psi},H_\lambda \phi_\lambda^{J\psi } \right\>\\
										&+\til T_\lambda(\xi^{J^2 \psi},\xi^\psi)
										+\til T_\lambda(\xi^\psi, \xi^{J^2 \psi})
										-2\til T_\lambda(\xi^{J\psi}, \xi^{J \psi}).
										\end{align*}
										By Lemma~\ref{lem.Jdec} and Lemma~\ref{lem.repT}, we see that
										\begin{align*}
											&\til T_\lambda(\xi^{J^2 \psi},\xi^\psi)
											+\til T_\lambda(\xi^\psi, \xi^{J^2 \psi})
											-2\til T_\lambda(\xi^{J\psi}, \xi^{J \psi})
											\\
											&=
											\int_\lambda^\infty d\mu\,\left(
											2\left\|G_\mu J\xi^\psi\right\|^2
											-2\mathrm{Re}\,\left\<G_\mu J^2\xi^\psi, G_\mu \xi^\psi\right\>
											\right).
											\end{align*}
											Using $G_\mu J\xi^\psi=H_\mu^{-1}J H_\mu G_\mu \xi^\psi$, the integrand can be rewritten as
											\begin{align*}
												&2\left\|G_\mu J\xi^\psi\right\|^2
												-2\mathrm{Re}\,\left\<G_\mu J^2\xi^\psi, G_\mu \xi^\psi\right\>
												\\
												&=
												\left\<G_\mu \xi^\psi, \left(2H_\mu JH_\mu^{-2}JH_\mu - H_\mu^{-1}J^2H_\mu-H_\mu J^2H_\mu^{-1} \right)G_\mu \xi^\psi \right\>.
												\end{align*}
												Since $\partial_\mu G_\mu \xi^\psi=-H_\mu^{-1} G_\mu \xi^\psi$ and $[J,[H_\mu,J]]=2|\nabla J|^2$, the above expression equals
												\[
												-2\frac{\partial}{\partial \mu}\left\<G_\mu \xi^\psi, (\underbrace{[J,H_\mu] H_\mu^{-1}[H_\mu,J] - |\nabla J|^2}_{A_\mu})G_\mu \xi^\psi \right\>,
												\]
												where $A_\mu$ is uniformly bounded in $\mu \ge \lambda>0$, by \eqref{eq.commbd} and $\sup_{\mu\ge \lambda} \|H^{-1}_\mu \|_{H^{-1}\to H^1}<\infty$.
												Since $\|G_\mu \xi^\psi \|^2_2 \to 0$ as $\mu \to \infty$, we have $\<G_\mu \xi^\psi, A_\mu G_\mu \xi^\psi \> \to 0$.
												Hence the fundamental theorem of calculus yields
												\[\til T_\lambda(\xi^{J^2 \psi},\xi^\psi)
												+\til T_\lambda(\xi^\psi, \xi^{J^2 \psi})
												-2\til T_\lambda(\xi^{J\psi}, \xi^{J \psi})=
											2\<G_\lambda \xi^\psi, A_\lambda G_\lambda \xi^\psi \>
												\]
												For the regular part, we deduce from $[H_\lambda,J^2]=2J[H_\lambda,J] -2|\nabla J|^2$ that
												\begin{align*}
												&\left\<\phi_\lambda^{J^2 \psi},H_\lambda \phi_\lambda^\psi  \right\>
												+\left\<\phi_\lambda^{ \psi},H_\lambda \phi_\lambda^{J^2\psi}  \right\>
												-2\left\<\phi_\lambda^{J \psi},H_\lambda \phi_\lambda^{J\psi } \right\>\\
												&=
												-2\left\<\phi_\lambda^{ \psi},|\nabla J|^2 \phi_\lambda^\psi  \right\>
												-2\<G_\lambda \xi^\psi, (A_\lambda +|\nabla J|^2) G_\lambda \xi^\psi \> -4\mathrm{Re}\<G_\lambda\xi^\psi,|\nabla J|^2\phi_\lambda^\psi\>.
													\end{align*}
													Combining all equations gives the desired result.
								\end{proof}
								\subsection{Energy Decomposition for Two Separated Groups of Particles}

								Our next task is to split the energy into a sum of energies of two separated groups of particles.
								The following arguments are modifications of~\cite[Sect.~5]{MS2019}.
								For $N_1+N_2=N$ and $M_1+M_2=M$, we write
								\begin{align*}
									A^\uparrow&=\{1,\dots, N_1\},\quad A^\downarrow =\{1,\dots, M_1\}\\
									B^\uparrow&=\{N_1+1,\dots, N\},\quad B^\downarrow =\{M_1+1,\dots, M\},
									\end{align*}
									and $n_A=N_1+M_1$, $n_B=N_2+M_2$.
									Then
									\[
									A=A^\uparrow \sqcup A^\downarrow,\quad B=B^\uparrow \sqcup B^\downarrow.
									\]
									We set
									\[
									X_A:=\left((x_i)_{i\in A^\uparrow}, (y_j)_{j\in A^\downarrow}\right),\quad
									X_B:=\left((x_i)_{i\in B^\uparrow}, (y_j)_{j\in B^\downarrow}\right).
									\]
									From now on, we write $F_A:=F_{N_1,M_1}$ and $F_B:=F_{N_2,M_2}$, as corresponding quadratic forms.
									Also, $\til F_A$ and $\til F_B$ denote the unrestricted quadratic forms.

									\begin{lemma}
										\label{lem.fourier}
										Let $\Lambda_1, \Lambda_2$ be as in Proposition~\ref{prop.subadd}.
										Suppose that $\psi \in D(\til F_\alpha)$ and $\mathrm{supp}\, \psi \subset \overline{\Lambda_1^{n_A}}\times \overline{\Lambda_2^{n_B}}$.
										Then we have
										\[
										\til F_{\alpha}[\psi]
										=\int\til F_A[\psi(\cdot,X_B)] \,dX_B + \int \til F_B[\psi(X_A,\cdot)]\,dX_A.
										\]
										\end{lemma}

										\begin{proof}
											By Corollary~\ref{cor.local}, we see $\xi_{ij}^\psi=0$ for $(i,j) \in (A^\uparrow \times B^\downarrow)\cup(B^\uparrow \times A^\downarrow)$.
											Let $\mathcal{F}_A$ and $\mathcal{F}_B$ be the Fourier transforms on the spaces $A$ and $B$, respectively.
											We denote the corresponding momenta by $\bp_A$ and $\bp_B$, and set $\xi_A:=(\xi_{\tau})_{\tau \in \mathcal P_A}$, $\xi_B:= (\xi_\sigma)_{\sigma \in \mathcal P_B}$, where $\mathcal P_A=A^\uparrow \times A^\downarrow$ and $\mathcal P_B=B^\uparrow \times B^\downarrow$.
											Explicitly, since
											\[
											\left(\mathcal{F}_B \psi\right)(X_A,\bp_B)=(2\pi)^{-\frac{3}{2}n_B}\int dX_B\, e^{-i \bp_B \cdot X_B}\psi(X_A,X_B), \quad \lambda_B=\lambda+|\bp_B|^2,
											\]
											we see, with $\lambda_A=\lambda+|\bp_A|^2$,
											\[
											\what{\psi}(\bp_A,\bp_B)=\what \phi_\lambda +\underbrace{\frac{1}{(2\pi)^{\frac{3}{2}}(|\bp_A|^2+\lambda_B)}\sum_{(i,j) \in \mathcal P_A}\what \xi_{ij}}_{\what{G_{\lambda_B}^A \xi_A}}
											+\underbrace{\frac{1}{(2\pi)^{\frac{3}{2}}(|\bp_B|^2+\lambda_A)}\sum_{(i,j) \in \mathcal P_B}\what \xi_{ij}}_{\what{G_{\lambda_A}^B\xi_B}}
											\]
											and thus
											\[
											\mathcal{F}_B\psi=\mathcal{F}_B( \phi_\lambda +G_\lambda \xi_B) +\sum_{(i,j) \in \mathcal P_A} G^A_{\lambda_B}\left(\mathcal{F}_B \xi_{ij}\right)(X_A,\bp_B),
											\]
											where $G_\lambda \xi_B \in H^1(dX_A)$.
											For fixed $\lambda>0$, we also write
											\[
											\mathcal F_B\psi-G_\lambda^A\mathcal F_B\xi_A
											=\mathcal F_B(\phi_\lambda+G_\lambda\xi_B)
											+(G_{\lambda_B}^A-G_\lambda^A)\mathcal F_B\xi_A \in L^2(d\bp_B;H^1(dX_A)).
											\]
											Hence
											\begin{align*}
												&\int d\bp_B \,\til F_A[(\mathcal{F}_B\psi)(\cdot,\bp_B)]\\
												&=
												\int d\bp_B \left[\int d\bp_A \left(|\bp_A|^2+|\bp_B|^2+\lambda\right)|\what \phi_\lambda(\bp_A,\bp_B)+\what{G_\lambda \xi_B}(\bp_A,\bp_B)|^2 \right.\\
												&\quad-\lambda _B\int \left|\what{\psi}(\bp_A,\bp_B) \right|^2\,d\bp_A -\frac{\alpha}{8\pi}\sum_{(i,j)\in \mathcal P_A}\int dP\,d\what\bp_i \,d\what \bk_j\,\left|\what{\xi}_{ij}(P,\what \bp_i, \what \bk_j,\bp_B) \right|^2\\
												&\quad+\frac{1}{8\pi\sqrt{2}}\sum_{(i,j)\in \mathcal P_A}\int dP\,d\what\bp_i \,d\what \bk_j\,L_\lambda(P,\what \bp_i, \what \bk_j,\bp_B)\left|\what \xi_{ij}(P,\what \bp_i, \what \bk_j,\bp_B) \right|^2\\
												&\quad-\frac{1}{(2\pi)^3}\sum_{(i,j)\neq (l,m)\in \mathcal P_A} \left.\int d\bp_A \frac{\what \xi_{ij}^\ast(P_{ij},\what \bp_i, \what \bk_j,\bp_B)\what \xi_{lm}(P_{lm},\what \bp_l, \what \bk_m,\bp_B)}{|\bp_A|^2+|\bp_B|^2+\lambda} \right],
												\end{align*}
												where $\what \bp_i$ and $\what \bk_j$ refer only to the momenta in $A$.
												Interchanging $A$ and $B$ and adding two identities, we obtain
												\begin{align*}
												&\int d\bp_B \,\til F_A[(\mathcal{F}_B\psi)(\cdot,\bp_B)]
												+\int d\bp_A \,\til F_B[(\mathcal{F}_A\psi)(\bp_A,\cdot)]\\
												&=
												\|(H_0+\lambda)^{1/2}\phi_\lambda\|_2^2-\lambda \|\psi\|_2^2-\frac{\alpha}{8\pi}{\|\xi\|_2^2}\\
												&\quad +\til T_\lambda[\xi_A]+\til T_\lambda[\xi_B]
												-2\mathrm{Re}\, \int d\bp_A d\bp_B\left(|\bp_A|^2+|\bp_B|^2+\lambda\right)(\what{G_\lambda \xi_A})^\ast \cdot \what{G_\lambda \xi_B},
												\end{align*}
												where we have used
												\begin{align*}
													|\what \phi_\lambda+\what{G_\lambda \xi_B}|^2
													+|\what \phi_\lambda+\what{G_\lambda \xi_A}|^2-|\what\psi|^2
													=|\what \phi_\lambda|^2-2 \mathrm{Re}\left((\what{G_\lambda \xi_A})^\ast \cdot \what{G_\lambda \xi_B}\right).
													\end{align*}
													We deduce from the definition of the off-diagonal term in \eqref{eqde.Toff} that
													\begin{align*}
														-2\mathrm{Re}\, \int d\bp_A d\bp_B\left(|\bp_A|^2+|\bp_B|^2+\lambda\right)(\what{G_\lambda \xi_A})^\ast \cdot \what{G_\lambda \xi_B}
														&=
														\til T^{\rm off}_\lambda[\xi]-\til T^{\rm off}_\lambda[\xi_A]-\til T^{\rm off}_\lambda[\xi_B]\\
														&=
														\til T_\lambda[\xi]-\til T_\lambda[\xi_A]-\til T_\lambda[\xi_B],
														\end{align*}
														where we have used $\xi_{ij}=0$ for $(i,j)\notin\mathcal P_A\cup\mathcal P_B$, as remarked at the beginning of the proof.
													 By Plancherel's theorem, we have
													 \[
													 \int \|\left(-\Delta_{X_A}+\lambda\right)^{1/2}\mathcal{F}_B (\psi -G_\lambda^A \xi_A) \|_2^2\,d\bp_B
													 =
													  \int \|\left(-\Delta_{X_A}+\lambda\right)^{1/2} (\psi -G_\lambda^A \xi_A) \|_2^2\,dX_B.
													 \]
													Applying Plancherel's theorem to the remaining terms proves the claim.
											\end{proof}
											\subsection{Proof of Subadditivity}
											In this subsection, we will give the
											\begin{proof}[Proof of Proposition~\ref{prop.subadd}]
											We restrict our attention to the product state $\psi=\psi_A\otimes\psi_B$, where $\psi_A$ and $\psi_B$ are normalized trial functions in the Dirichlet form domains for $\Lambda_1$ and $\Lambda_2$, respectively.
											The product state does not necessarily belong to the full form domain, so that we cut it off near configurations in which a contact occurs in each group simultaneously.

											For $\tau=(i,j)\in\mathcal P_A$ and $\sigma=(l,m)\in\mathcal P_B$, let $r_\tau=x_i-y_j$ and $r_\sigma=x_l-y_m$.
											We also define $R_{\tau \sigma}:=(|r_\tau|^2+|r_\sigma|^2)^{1/2}$.
											We localize the product state to exclude simultaneous contacts in the two groups.
											Let $0<\epsilon<1/2$. We take $h \in C^\infty(\R)$ so that $0\le h \le 1$ and
											\[
											h(t)=1 \quad(t\ge 1); \quad h(t)=0 \quad (t\le 0).
											\]
											The cutoff function we will use is
											\[
											\theta_\epsilon:=\frac{\pi}{2}\prod_{\tau\in\mathcal P_A,\,\sigma\in\mathcal P_B}h\left(\frac{\ln(R_{\tau\sigma}/\epsilon^2)}{|\ln\epsilon|}\right),\quad \chi_\epsilon:=\sin\theta_\epsilon,\quad \eta_\epsilon:=\cos\theta_\epsilon,
											\]
											where we have defined $\theta_\epsilon=0$ if $R_{\tau\sigma}=0$ for some $\tau \in \mathcal{P}_A$ and $\sigma \in \mathcal{P}_B$.
											Let $h_A:=\prod_{\tau\in\mathcal P_A}h(4|r_\tau|/\epsilon^2-1)$ and define $h_B$ similarly.
											Then, the functions $h_A \psi_A$ and $h_B \psi_B$ belong to $H^1$ by Lemma~\ref{lem.Jdec}.
											If $\chi_\epsilon (1-h_A)\ne 0$,  then $|r_\sigma|>\sqrt{3}\,\epsilon^2/2$ in $B$, and thus $h_B=1$.
											Thus $\psi_\epsilon:=\chi_\epsilon\psi$ satisfies
											\[
											\psi_\epsilon=\chi_\epsilon\left((h_A\psi_A)\otimes\psi_B\right)+\chi_\epsilon(1-h_A)\left(\psi_A\otimes(h_B\psi_B)\right),
											\]
											which implies $\psi_\epsilon \in D(\til F_\alpha)$.
											Indeed, for $u\in D(F_A)$ and $v\in H^1(\R^{3n_B})$, we split
											\[
											u\otimes v =\phi_\lambda^u \otimes v+  \underbrace{\left(G_\lambda^A \xi^u\right)\otimes v -G_\lambda \left(\xi^u \otimes v \right)}_{w_\lambda}
											+G_\lambda\left(\xi^u \otimes v\right)
											\]
											  Since
											\[
											 (|\bp_A|^2+|\bp_B|^2+\lambda)\left|(|\bp_A|^2+\lambda)^{-1}-(|\bp_A|^2+|\bp_B|^2+\lambda)^{-1}\right|^2\le |\bp_B|^2(|\bp_A|^2+\lambda)^{-2},
											\]
											we infer that
											\[
											\left\| (H_0+\lambda)^{1/2}w_\lambda \right\|_2^2
											\le
											\int \,d\bp_A \,d\bp_B\,|\bp_B|^2\left|\what{G_\lambda^A \xi^u}(\bp_A) \right|^2|\what v(\bp_B)|^2
											=
											\|G_\lambda^A \xi^u  \|_2^2 \| \nabla v\|^2<\infty,
											\]
											which shows $w_\lambda \in H^{1}$. Therefore, $u\otimes v\in D(\til F_\alpha)$.
											The same argument applies with $A$ and $B$ interchanged.
											Lemma~\ref{lem.Jdec} now gives $\psi_\epsilon\in D(\til F_\alpha)$.

											For $R=(x_i+y_j)/2$, we write
											\[
											H_0^A=-2\Delta_{r_\tau}+K_\tau,\quad K_\tau=-\frac{\Delta_R}{2}-\sum_{l\neq i}\Delta_{x_l}-\sum_{m\neq j}\Delta_{y_m},
											\]
											where both sums are taken in $A$. Let $X_\tau$ denote $R$ together with the remaining particle coordinates in $A$.
											Since
											\[
											 (G_\lambda^A\xi_\tau^{\psi_A})(r_\tau,\cdot)=(8\pi|r_\tau|)^{-1}e^{-|r_\tau|\sqrt{(K_\tau+\lambda)/2}}\xi_\tau^{\psi_A},
											\]
											we have
											\[
											\int_{|r_\tau|<D}\left|G_\lambda^A\xi_\tau^{\psi_A}\right|^2\,dX_A
											\le
											C\|\xi_\tau^{\psi_A}\|^2_2\int_{|s|<D} \frac{ds}{|s|^2}
											\le CD\|\xi_\tau^{\psi_A}\|_2^2.
											\]
											For each other charge $\xi_{i'j'}^{\psi_A}$, at least one particle in $\tau$ is outside the corresponding pair.
											Suppose first $i'\neq i$.
											Recalling
											\[
											\left\|\nabla_{x_i}G_\lambda^A\xi_{i'j'}^{\psi_A}\right\|_2^2
											\le C\|\xi_{i'j'}^{\psi_A}  \|_{H^{1/2}}^2,
											\]
											we deduce from Hardy's inequality that
											\begin{align*}
													\int_{|x_i-y_j|<D}\left|G_\lambda^A\xi_{i'j'}^{\psi_A}\right|^2\,dX_A
													&\le
													D^2 \int\frac{\left|G_\lambda^A\xi_{i'j'}^{\psi_A}\right|^2}{|x_i-y_j|^2}\,dX_A
													\le CD^2.
												\end{align*}

												For other $(i,j)\neq (i',j')$ with $i'=i$, we replace $\nabla_{x_i}$ with $\nabla_{y_j}$.
												A similar argument can be used for remaining terms, and thus we have
											\[
											\int_{|R_{\tau\sigma}|<D}|\psi|^2\,dX\le
											\left(\int_{|r_\tau|<D}|\psi_A|^2\,dX_A\right)
											\left(\int_{|r_\sigma|<D}|\psi_B|^2\,dX_B\right)
											\le CD^2.
											\]
											Now we claim that as $\epsilon \to 0$
											\begin{equation}
												\label{eq.log}
												\int |\nabla \theta_\epsilon|^2|\psi|^2\,dX\le \frac{C}{|\ln \epsilon|}\to 0.
												\end{equation}
												Indeed, we note that
												\[
												|\nabla \theta_\epsilon|
												\le C\sum_{\tau, \sigma}\left|\nabla h\left(\frac{\ln (R_{\tau \sigma} /\epsilon^2)}{|\ln \epsilon|}\right)\right|
												\le
												C|\ln \epsilon|^{-1}\sum_{\tau,\sigma}\frac{\mathbbm{1}_{\{\epsilon^2<R_{\tau\sigma}<\epsilon\}}}{R_{\tau \sigma}}.
												\]
												Setting $D_j=2^{-j}\epsilon$, we cover the region by the union of $D_j/2 \le R_{\tau\sigma}<D_j$.
												Since $D_j>\epsilon^2$ is equivalent to $j<\log_2(1/\epsilon)$,  we see
												\begin{align*}
													\int_{\epsilon^2<R_{\tau\sigma}<\epsilon}
													\frac{|\psi|^2}{R_{\tau\sigma}^2}\,dX
													&\le
													\sum_{0\le j<\log_2(1/\epsilon)}
													\frac{4}{D_j^2}\int_{R_{\tau\sigma}<D_j}|\psi|^2\,dX
													\le C|\ln\epsilon|.
												\end{align*}
												Combining this with the bound on $|\nabla \theta_\epsilon|$, we obtain
												\begin{align*}
													\int |\nabla \theta_\epsilon|^2|\psi|^2\,dX
													\le
													\frac{C}{|\ln \epsilon|^2}\sum_{\tau,\sigma}\int_{\epsilon^2<R_{\tau\sigma}<\epsilon}\frac{|\psi|^2}{R_{\tau\sigma}^2}\,dX
													\le
												\frac{C}{|\ln \epsilon|},
													\end{align*}
													which shows \eqref{eq.log}.

											Let $\til\psi_\epsilon:=\eta_\epsilon\psi$. For almost every $X_B$, the IMS formula gives
											\begin{align*}
												F_A[\psi_\epsilon(\cdot,X_B)]
												&=
												F_A[\psi_A]|\psi_B(X_B)|^2-F_A[\til\psi_\epsilon(\cdot,X_B)]\\
												&\quad+\int|\nabla_{X_A}\theta_\epsilon(X_A,X_B)|^2|\psi(X_A,X_B)|^2\,dX_A.
												\end{align*}
												Since the cutoffs preserve antisymmetry within each group, Theorem~\ref{thm.NM} gives $F_A[\til\psi_\epsilon(\cdot,X_B)]\ge -C\|\til\psi_\epsilon(\cdot,X_B)\|_2^2$.
												Applying Lemma~\ref{lem.fourier} to $\psi_\epsilon$ and combining this with the analogous estimate for group $B$, we obtain
												\[
												\til F_\alpha[\psi_\epsilon]
												\le
												F_A[\psi_A]+F_B[\psi_B]+C\|\til\psi_\epsilon\|_2^2+\int|\nabla\theta_\epsilon|^2|\psi|^2\,dX.
												\]
												Finally, we antisymmetrize $\psi_\epsilon$ by
												\[
												\mathcal A\psi_\epsilon:=
												\frac{\sqrt{D_{N,M}}}{N!M!}
												\sum_{\pi \in \mathfrak S_N} \sum_{\til\pi \in \mathfrak S_M}
												\mathrm{sgn}\,(\pi)\mathrm{sgn}\,(\til\pi)\,U_{\pi,\til \pi}\psi_\epsilon
												\]
												where $D_{N,M}=\binom{N}{N_1}\binom{M}{M_1}$ and $U_{\pi,\til\pi}$ stands for the permutation with respect to the $\bx_N$ and $\by_M$ variables by $\pi$ and $\til \pi$, respectively.
												By antisymmetry within each group, we infer that
											\begin{align*}
												\frac{\sqrt{D_{N,M}}}{N!M!}
												\sum_{\substack{\pi(A^\uparrow)=\pi_0(A^\uparrow)\\
														\til\pi(A^\downarrow)=\til\pi_0(A^\downarrow)}}
												\mathrm{sgn}(\pi)\mathrm{sgn}(\til\pi)
												U_{\pi,\til\pi}\psi_\epsilon
												&=\frac{1}{\sqrt{D_{N,M}}}
												\mathrm{sgn}(\pi_0)\mathrm{sgn}(\til\pi_0)
												U_{\pi_0,\til\pi_0}\psi_\epsilon,
											\end{align*}
											for some fixed $\pi_0, \til\pi_0$.
											Then $\|\mathcal A\psi_\epsilon\|_2^2=\|\psi_\epsilon\|_2^2$ follows by a direct computation.
												Taking a partition of unity separating the supports, the IMS formula also gives $F_\alpha[\mathcal A\psi_\epsilon]=\til F_\alpha[\psi_\epsilon]$.
											 For sufficiently small $\epsilon$, we obtain from  $\mathcal A\psi_\epsilon\in D(F_\Lambda^D)$ that
												\[
												E_\Lambda^D(N,M;\alpha)\le \frac{F_\alpha[\mathcal{A}\psi_\epsilon]}{\|\mathcal{A}\psi_\epsilon\|_2^2}.
												\]
												Now dominated convergence gives $\|\psi_\epsilon\|_2\to1$ and $\|\til\psi_\epsilon\|_2\to0$.
												Letting $\epsilon\searrow0$ and using~\eqref{eq.log}, we arrive at
												\[
												E_\Lambda^D(N,M;\alpha)\le
												\limsup_{\epsilon\searrow0} \frac{\til F_\alpha[\psi_\epsilon]}{\|\psi_\epsilon\|_2^2}
												\le
												F_A[\psi_A]+F_B[\psi_B].
												\]
												Taking the infimum over the normalized trial functions $\psi_A$ and $\psi_B$ completes the proof.
											\end{proof}

								\section{Thermodynamic Limit in Three Dimensions}
								\label{sect.thermolim}
								In this section, we prove the existence of the thermodynamic limit by a standard subadditivity argument~\cite{Ruelle}.

									\begin{proof}[Proof of Theorem~\ref{thm.thelim}]
										Let $e(\alpha)$ denote the lower bound on the energy density obtained from Theorem~\ref{thm.NM}:
										\[
										e(\alpha):=-4\alpha_+^2\dfrac{\rho_\uparrow \rho_\downarrow}{\rho_\uparrow+\rho_\downarrow},  \qquad (\alpha_+:=\max(0,\alpha)).
										\]
										Combining Theorem~\ref{thm.NM} with the ground state energy of the free Fermi gas leads to
										\[
										e(\alpha)
										\le
										\liminf_{L\to\infty}\frac{E_\Lambda^D(N_L,M_L;\alpha)}{L^3}
										\le
										\limsup_{L\to\infty} \frac{E_\Lambda^D(N_L,M_L;\alpha)}{L^3}
									\le
									c_\mathrm{TF}\left(\rho^{5/3}_\uparrow+\rho^{5/3}_\downarrow\right).
										\]
										We fix some sequences $N_L$ and $M_L$ obeying the assumption, and in passing to subsequences, we can take $L_j$ so that
										\[
										\lim_{j\to\infty}\frac{E_{\Lambda_j}^D(N_{L_j},M_{L_j};\alpha)}{L_j^3} =\liminf_{L\to\infty}\frac{E_\Lambda^D(N_L,M_L;\alpha)}{L^3}.
										\]
										The following strategy is similar to the proof of~\cite[Lem.~3.7]{CFR}.
										Fix $0<\delta<1$ and $d>0$, and let $h_j:=L_j+d$.
										We define the two open boxes
										\begin{equation}
											\Lambda^\delta:=(0,(1-\delta)L)\times(0,L)^2,\qquad
											\til\Lambda^\delta:=((1-\delta)L,L)\times(0,L)^2
											\end{equation}
											and consider the cells $C_k:=h_j k +(0,h_j)^3$, $k\in\Z_{\ge 0}^3$.
											In each cell $C_k \subset \Lambda^\delta$, we place a concentric translate of $\Lambda_j=(0,L_j)^3$ (see Fig.~\ref{fig}).
											These cubes are at mutual distance at least $d$ and at distance at least $d/2$ from $\til \Lambda^\delta$.
											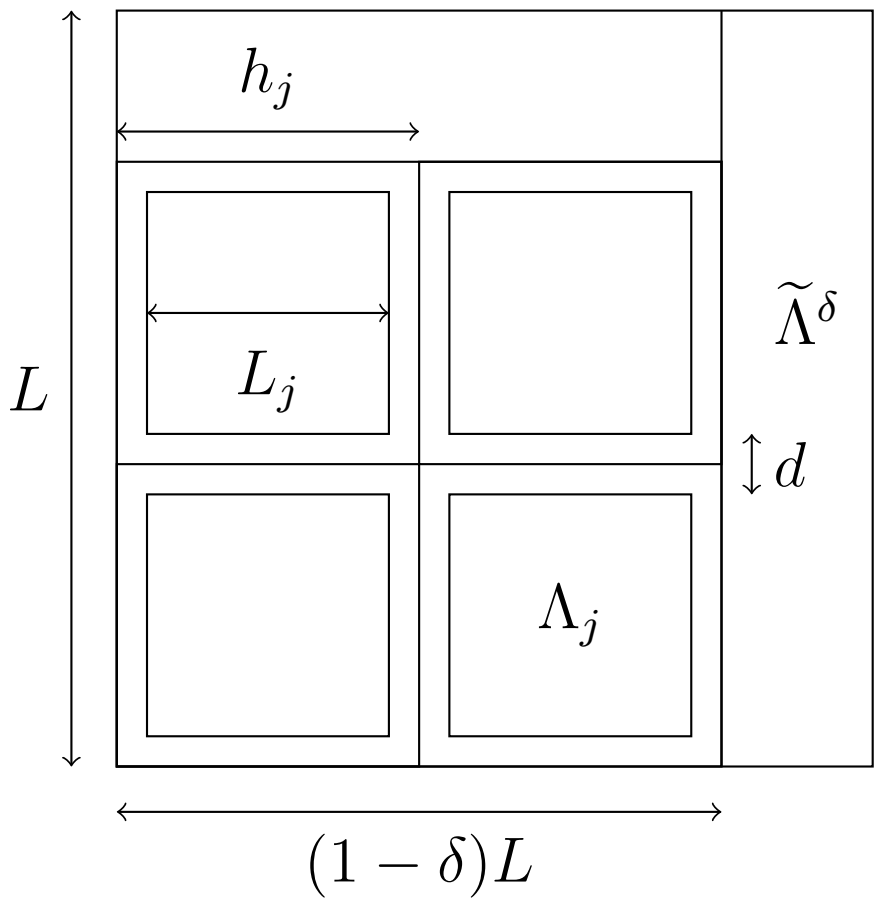
\begin{figure}[t]
									\begin{tikzpicture}
										\draw (0,0) rectangle (5,5);
										\draw (0,0) rectangle (4,4);
										\draw (0.2,0.2) rectangle (1.8,1.8);
										\draw (0,0) rectangle (2,2);
										\draw (2,2) rectangle (4,4);
										\draw[<->] (0,4.2) -- (2,4.2);
										 \node[above] at (1,4.2) {$h_j$};
										\draw (2.2,2.2) rectangle (3.8,3.8);
										\draw[<->] (0.2,3) -- (1.8,3);
										\node[above] at (1,2.2) {$L_j$};
										\draw (2.2,0.2) rectangle (3.8,1.8);
										\node at (3,1) {$\Lambda_j$};
										\draw (0.2,2.2) rectangle (1.8,3.8);
										\draw[<->] (-0.3,0) -- (-0.3,5);
										 \node[left] at (-0.3,2.5) {$L$};
										 \draw[<->] (0,-0.3) -- (4,-0.3);
										  \draw[<->] (4.2,1.8) -- (4.2,2.2);
										  \node[right] at (4.2,2) {$d$};
										  \draw (4,0) -- (4,5);
										  \node[right] at (4.2,3) {$\til \Lambda^\delta$};
										 \node[below] at (2,-0.3) {$(1-\delta)L$};
									\end{tikzpicture}
									\caption{The cubes $\Lambda_j$ and $C_k$}
									\label{fig}
									\end{figure}
									For each $j$ the number $K_{L,j}$ of the cells satisfies
									\begin{equation}
										\label{eq.numL}
									\frac{1}{L^3}\underbrace{\left\lfloor\frac{(1-\delta)L}{h_j}\right\rfloor \times \left\lfloor\frac{L}{h_j}\right\rfloor^2}_{K_{L,j}} \to \frac{1-\delta}{h_j^3}.
									\end{equation}
									Now we take another pair of sequences $N_L', M_L'$ obeying the assumption so that
									\[
									\frac{N_L'}{L^3}\to \rho_\uparrow,\quad \frac{M_L'}{L^3}\to \rho_\downarrow.
									\]
									Then we write the residual particle number in $\til\Lambda^\delta$ as
									\[
									\til N_{L,j}:=N_L'-K_{L,j}N_{L_j},\quad \til M_{L,j}:=M_L'-K_{L,j}M_{L_j}.
									\]
									Clearly, as $L\to\infty$
									\[
									\frac{\til N_{L,j}}{L^3}\to \rho_\uparrow-\frac{1-\delta}{h_j^3}N_{L_j}=:q_{\uparrow,j,\delta};\quad
									\frac{\til M_{L,j}}{L^3}\to \rho_\downarrow-\frac{1-\delta}{h_j^3}M_{L_j}=:q_{\downarrow,j,\delta}.
									\]
									Here $q_{\sigma,j,\delta} \to \delta \rho_\sigma>0$ as $j\to\infty$.
									By Proposition~\ref{prop.subadd}, we have
									\[
									E_{\Lambda}^D\left(N_L',M_L';\alpha\right)
									\le
									K_{L,j}E^D_{\Lambda_j}\left( N_{L_j},M_{L_j};\alpha\right)
									+
									E^D_{\til\Lambda^\delta}\left(\til N_{L,j},\til M_{L,j};\alpha\right).
									\]
									Since
									\[
									E^D_{\til\Lambda^\delta}\left(\til N_{L,j},\til M_{L,j};\alpha\right)
									\le
									E^{\rm free}_{\til\Lambda^\delta}\left(\til N_{L,j},\til M_{L,j}\right),
									\]
									where  $E^{\rm free}$ stands for the Dirichlet ground state energy of the free Fermi gas, we obtain
									\begin{align*}
										\limsup_{L\to\infty}\frac{E_{\Lambda}^D\left(N_L',M_L';\alpha\right)}{L^3}
										&\le
										\frac{1-\delta}{h_j^3}E^D_{\Lambda_j}\left(N_{L_j},M_{L_j};\alpha\right)
										+c_{\rm TF}\delta^{-2/3}\sum_{\sigma=\uparrow, \downarrow}q_{\sigma,j,\delta}^{5/3}.
										\end{align*}
										Taking $j\to \infty$ implies that
										\begin{align*}
										\lim_{j\to\infty}\frac{1-\delta}{h_j^3}E^D_{\Lambda_j}\left(N_{L_j},M_{L_j};\alpha\right)
										&=
										(1-\delta)\liminf_{L\to\infty}\frac{E_\Lambda^D(N_L,M_L;\alpha)}{L^3}\\
										\lim_{j\to\infty}c_{\rm TF}\delta^{-2/3}\sum_{\sigma=\uparrow, \downarrow}q_{\sigma,j,\delta}^{5/3}
										&=\delta c_{\rm TF}\sum_{\sigma=\uparrow, \downarrow}\rho_\sigma^{5/3}.
										\end{align*}
										As $\delta \to 0$, we arrive at
										\[
										\limsup_{L\to\infty}\frac{E_{\Lambda}^D\left(N_L',M_L';\alpha\right)}{L^3}
										\le
										\liminf_{L\to\infty}\frac{E_\Lambda^D(N_L,M_L;\alpha)}{L^3}
										\]
										These sequences were chosen arbitrarily, and thus the limit is independent of their choices.
										We conclude the proof of Theorem~\ref{thm.thelim}.
										\end{proof}

										Finally, we prove a simple consequence of Theorem~\ref{thm.thelim} and Proposition~\ref{prop.subadd}.
										\begin{proof}[Proof of Corollary~\ref{cor.therlim}]
											By Theorem~\ref{thm.thelim}, we have the lower bound
											\[
											E_\alpha(\rho,\rho)\ge -2\alpha^2 \rho.
											\]
											For $Q_l:=(0,l)^3$, we claim that for sufficiently large $l$
											\begin{equation}
												\label{eq.2ubound}
											E_{Q_l}^D(1,1;\alpha)\le -2 \alpha^2+Cl^{-2}.
											\end{equation}
											Indeed, for $r=x-y$ and $R=(x+y)/2$, consider
											\[
											-\Delta_x-\Delta_y=-\frac{\Delta_R}2-2\Delta_r.
											\]
											For $\alpha>0$, the relative Hamiltonian $H_\alpha^{\rm rel}$ has a unique bound state~\cite[Eqs.~(1.1.34)--(1.1.35)]{AGHH}
											\[
											\psi_\alpha (r):=\sqrt{\frac{\alpha}{2\pi}}\frac{e^{-\alpha|r|}}{ |r|},\quad H^{\rm rel}_\alpha \psi_\alpha(r)=-2\alpha^2 \psi_\alpha (r).
											\]
											Let $f\in C_c^\infty((1/4,3/4)^3)$ with $\|f\|_2=1$ and let $h \in C_c^\infty(B_{1/2}(0))$ be a function obeying $0\le h\le 1$ and  $h(r)=1$ for small $|r|$.
											We define
											\[
											f_l(R)=l^{-3/2}f\left(\frac{R}{l}\right),\quad h_l(r):= h\left(\frac{r}{l}\right),
											\]
											and
											\[
											\phi_l(x,y):=f_l(R)\frac{h_l(r)\psi_\alpha(r)}{\|h_l \psi_\alpha\|_2}.
											\]
											Then $\mathrm{supp}\, \phi_l \subset Q_l\times Q_l$.
											 Since $h_l=1$ near the origin, integration by parts yields
											\[
											F_\alpha[\phi_l]=-2\alpha^2+\frac{\|\nabla f_l\|_2^2}{2}+2\frac{\|\psi_\alpha \nabla h_l \|_2^2}{\|h_l \psi_\alpha\|_2^2}
												\le -2\alpha^2+Cl^{-2},
											\]
											which shows \eqref{eq.2ubound}.

											Next, we take $l=\rho^{-1/3}/2$ and $L=2nl$ with $n \in \Z_{>0}$.
											As in the proof of Theorem~\ref{thm.thelim}, for each $k \in \{0,1,\dots,n-1\}^3$, we place one particle of each species in the cube $Q_{l,k}:=2lk+(l/2, 3l/2)^3$ at the center of the cell $2lk+(0,2l)^3$.
											The cubes $Q_{l,k}$ are at mutual distance at least $l$.
											By Proposition~\ref{prop.subadd}, we obtain
											\[
											E_{(0,L)^3}^D\left(n^3,n^3;\alpha\right)
										\le n^3 E_{Q_l}^D(1,1;\alpha).
											\]
											Since
											\[
											\frac{n^3}{L^3}=\frac{1}{(2l)^3}=\rho,
											\]
											letting $n\to \infty$, we arrive at
											\[
											E_\alpha(\rho,\rho)\le \rho E_{Q_l}^D(1,1;\alpha)
											\le -2\alpha^2\rho +C\rho^{5/3},
											\]
											which shows~\eqref{eqcor.low}.

											Finally, combining Theorem~\ref{thm.NM} with the above arguments leads to
											\[
											-2N\alpha^2
											\le E_{\rm GS}(N,N;\alpha)
											\le
											NE_{Q_l}^D(1,1;\alpha)
											\le
											-2N\alpha^2+CNl^{-2}.
											\]
											Letting $l\to\infty$ completes the proof.
											\end{proof}

	\section*{Acknowledgments}
	The author thanks Yusuke Nishida for his informal lecture on systems of point interactions at RIKEN in September 2025, which inspired the present work.
	She also thanks Masaru Hongo for organizing the workshop and for many helpful discussions since then.
This research is partially supported by JSPS KAKENHI Grant Number JP26K16996.


\section*{AI declaration}
The entire manuscript was written by the author.
The crucial idea of introducing a logarithmic cutoff to exclude simultaneous contacts in the two groups was obtained with the help of GPT-6.0 Astra, and implemented through the cutoff function $\theta_\epsilon$ in the proof of Proposition~\ref{prop.subadd}.
ChatGPT was also used to assist in checking calculations and arguments and in editing the English of the manuscript.
The author takes full responsibility for the content.

	\end{document}